\documentclass[aps,pre,reprint,superscriptaddress,floatfix,nofootinbib,longbibliography]{revtex4-2}
\usepackage[T1]{fontenc}
\usepackage{lmodern}
\usepackage{amsmath,amssymb,graphicx,booktabs,array}
\usepackage[dvipsnames]{xcolor}
\usepackage{hyperref}
\hypersetup{colorlinks=true,linkcolor=NavyBlue,citecolor=ForestGreen,urlcolor=NavyBlue}
\newcommand{\Prob}{\mathbb P}
\newcommand{\E}{\mathbb E}
\newcommand{\Id}{\mathrm{Id}}
\begin{document}
\widowpenalty=10000
\clubpenalty=10000

\title{Subset contraction and shape evolution in Brownian particle systems with singular attraction}

\author{Hakeem Hannoon}
\email{hakeemhannoon@gmail.com}
\affiliation{Department of Mathematics and Statistics, University of Saskatchewan, Saskatoon, Saskatchewan S7N 5E6, Canada}
\author{Damir Kinzebulatov}
\email{damir.kinzebulatov@mat.ulaval.ca}
\affiliation{D\'epartement de math\'ematiques et de statistique, Universit\'e Laval, Qu\'ebec, Qu\'ebec G1V 0A6, Canada}
\author{Alexey Shevyakov}
\email[Corresponding author: ]{shevyakov@math.usask.ca}
\affiliation{Department of Mathematics and Statistics, University of Saskatchewan, Saskatoon, Saskatchewan S7N 5E6, Canada}

\begin{abstract}
Aggregation under diffusion and attraction involves changes in both
the size and shape of interacting groups of randomly moving particles. 
Understanding their relation, in particular,
the influence of surrounding particles, is essential for describing
how concentrated structures develop. We investigate these questions
for Brownian particles with logarithmic pair attraction. An exact
evolution identity for mean relative anisotropy is derived, separating the contributions
of Brownian motion and attraction, and relating shape changes to the
directions of interacting particle pairs. Simulations show increasing
anisotropy during contraction and expansion. In the simulations, expanding clouds with mutual attraction were found
to have greater mean shape anisotropy at the same observation time
than clouds evolving from the same initial positions under Brownian motion alone. 
After removing the motion of the center and changes in overall size by translation and scaling,
we establish conditions under which clouds with different initial shapes approach the same equilibrium distribution of relative particle positions.
Their limiting mean anisotropy is therefore independent of the initial shape. For
designated subsets, controlled changes in the initial surrounding
configuration show that nearby particles can promote contraction.
Contraction probability and the timing among contracting trajectories
respond differently to changes in the surroundings. These results
connect microscopic attraction with collective shape and quantify
how a group's environment influences its aggregation.
\end{abstract}
\maketitle
\raggedbottom
\section{Introduction}\label{sec:intro}

The competition between random motion and attraction occurs in many
physical and biological systems. In colloidal suspensions, attractive
interactions promote cluster formation, and the geometry of these
clusters influences the structure and onset of gelation
\cite{WhitmerLuijten2011}. In biological aggregation, cells respond
to chemical signals emitted by other cells, producing collective
concentration from initially dispersed populations \cite{KellerSegel1970}.
Attractive capillary interactions can likewise produce collective
clustering of colloidal particles at fluid interfaces
\cite{DominguezOettelDietrich2010}.

These examples motivate the study of particle configurations alongside
their overall concentration. We consider Brownian particles with
logarithmic pair attraction. In two dimensions, this interaction arises
in particle approximations of the parabolic--elliptic Keller--Segel
model of chemotaxis with a rapidly equilibrating
chemical field and in models of self-gravitating Brownian particles
\cite{FJ,CM}. The extension studied here retains the logarithmic
potential in higher dimensions, allowing the effects of particle
geometry to be examined under the same interaction law.

We examine how cloud shape evolves during contraction and expansion,
and how the surrounding configuration influences the contraction of
a designated particle group. Changes in overall size and changes in
relative spatial extent describe different aspects of aggregation.
Their relation is therefore important when interpreting the formation
of concentrated particle groups.

The positions of $N$ particles in free space $\mathbb R^d$, with
spatial dimension $d\ge2$, satisfy
\begin{equation}\label{eq:particles}
 dX_i=-\frac{\kappa}{N}\sum_{j\ne i}
 \frac{X_i-X_j}{|X_i-X_j|^2}\,dt+\sqrt2\,dW_i,
 \quad i=1,\ldots,N.
\end{equation}
Here $X_i(t)$ is the position of particle $i$ at time $t$, and $W_i$ are independent standard $d$-dimensional Brownian motions,
the diffusivity is one, and $\kappa\ge0$ is the attraction strength.
The pair drift is the negative gradient of a logarithmic potential.
This particle system and its relation to the planar Keller--Segel
equation have been studied in Refs.~\cite{FJ,CattiauxPedeches2016,FT}.
For this singular interaction, the total spread satisfies an exact
one-dimensional stochastic equation. The construction of the process,
the time interval on which it is defined, and the conditions for using that equation are discussed in
Sec.~\ref{sec:radial-theory}.

The existing collision theory for \eqref{eq:particles}  identifies parameter ranges in
which particle groups can meet. Fournier and Tardy \cite{FT}
separate the motion into the center, radius, and normalized
configuration; Tardy \cite{Tardy2026} establishes further
uniqueness and convergence results. These results provide the
probabilistic framework for our study. Our focus is on the
geometric information needed to describe aggregation beyond
the evolution of the total spread. Clouds with the same spread
can have different relative extents along their principal
directions, and increasing anisotropy can accompany either
contraction or expansion. Likewise, the initial size and shape
of a designated subset do not specify the influence of its
surroundings on its subsequent contraction.

We investigate these effects through an exact anisotropy
balance, independent equilibrium calculations, and controlled
numerical comparisons. The balance identifies how the geometry
of particle-pair directions determines the interaction
contribution to shape evolution. The equilibrium calculations
quantify the effect of attraction on normalized configurations,
while the subset comparisons isolate the influence of the
initial surrounding arrangement. Observations at prescribed
positive sizes and within finite times connect these geometric
effects to measurable contraction probabilities and times.

We characterize cloud shape by the relative extents of the particle
distribution along its principal directions. Their inequality,
measured by relative anisotropy, is a standard description of polymer
and particle shape \cite{TheodorouSuter1985,RudnickGaspari,AronovitzNelson}.
The shape evolution of independent Brownian particles is described by
Kendall's theory of Euclidean shape diffusion \cite{Kendall1990}.
For interacting particles, the tensor virial identity describes the
evolution of their second moment \cite{CM}. Starting from this
identity, we derive an exact balance for mean relative anisotropy.
Its interaction contribution relates changes in shape to the directions
of particle-pair separations. Numerical evaluation of the contributions
provides a direct test of this relation.

Attraction produces greater mean anisotropy in the simulated expanding
clouds than in matched Brownian clouds without attraction. Among clouds
that contract to half their initial spread, mean anisotropy also
exceeds its initial value. Does the long-time distribution of shapes depend on the initial arrangement? To answer this question, we center each
configuration and rescale it to a fixed size. Adapting the planar
construction to three dimensions, we establish an equilibrium
distribution for these normalized configurations and convergence to it
from every initially collision-free configuration under the parameter conditions stated below. The limiting distribution is the same for all these starting configurations.
For six particles we calculate the equilibrium mean anisotropy by
direct integration. We then follow two initially distinct shapes for
the same duration in rescaled time, independently of their overall
contraction or expansion. At the weaker attraction both groups agree
with the predicted mean to the prescribed accuracy. At the stronger attraction the mean over the same interval increases for both starting shapes.

For designated subsets, we preserve the initial positions of their
members and increase the distances of the surrounding particles from
the subset center. The measured contraction fraction decreases in the
tested configurations. The contribution of outside particles to
subset motion is established in Refs.~\cite{FJ,ZF}; we quantify its
effect on contraction probability and on the timing among the
trajectories that contract. Together, the shape and subset comparisons
relate collective aggregation to the geometry of particle interactions.

In Section~\ref{sec:model}, we define the observations and develop the
radial first-passage comparison. In Section~\ref{sec:subsets}, the
influence of surrounding particles is examined. Shape measurements
during contraction and expansion are presented in
Section~\ref{sec:geometry}, followed in Section~\ref{sec:balance} by the
anisotropy balance, its numerical verification, and the equilibrium comparison.
In Section~\ref{sec:conclusions}, we discuss the physical implications
and scope of the results. Proofs are presented in
Appendices~\ref{app:collision-control}--\ref{app:angular-equilibrium};
the numerical algorithm is described in the paper
\cite{CPC}.

\section{Particle groups, observed events, and radial theory}\label{sec:model}

\subsection{Size and first-passage observations}

For a designated set $S$ of $k$ particle labels, define its center
and spread by
\begin{equation}\label{eq:spread}
 \bar X_S=\frac1k\sum_{i\in S}X_i,\qquad
 R_S=\frac12\sum_{i\in S}|X_i-\bar X_S|^2.
\end{equation}
The spread is proportional to the mean-square distance from the
group's center; the root-mean-square distance is $\sqrt{2R_S/k}$.
For the entire cloud, the subscript is omitted:
\begin{equation}\label{eq:R}
 \bar X=\frac1N\sum_{i=1}^N X_i,\qquad
 R=\frac12\sum_{i=1}^N|X_i-\bar X|^2.
\end{equation}
The labels in $S$ are fixed at the start. Particles that subsequently
approach the group keep their original labels.

A contraction event is the first arrival at a lower spread level
$a_S$, provided it precedes arrival at the upper level $b_S$.
The two first-arrival times are
\begin{equation}\label{eq:stopping}
\begin{aligned}
 \tau_{a,S}&=\inf\{t\ge0:R_S(t)\le a_S\},\\
 \tau_{b,S}&=\inf\{t\ge0:R_S(t)\ge b_S\}.
\end{aligned}
\end{equation}
A time is infinite if its level is never reached. The observation
ends at a maximum time $T$. The whole-cloud levels and the subset
levels used below are
\begin{equation}\label{eq:levels}
\begin{gathered}
 a=0.05,\qquad b=4,\qquad T=2,\\
 a_S=a\frac{k-1}{N-1},\qquad b_S=b\frac{k-1}{N-1}.
\end{gathered}
\end{equation}
Thus the thresholds impose the same value of $R_S/(k-1)$ for every
group. They correspond to different absolute sizes when $k$ changes;
comparisons between group sizes must preserve this normalization.
Unless stated otherwise, the initial whole-cloud spread is $R_0=R(0)=1$.

The contraction probability and its estimate from $M$ independent
realizations are
\begin{equation}\label{eq:incidence}
\begin{aligned}
 F_{a,S}(t)&=\Prob(\tau_{a,S}\le t,\ \tau_{a,S}<\tau_{b,S}),\\
 \widehat F_{a,S}(t)&=\frac1M\sum_{r=1}^{M}
 \mathbf1_{\{\tau^{(r)}_{a,S}\le t,\ \tau^{(r)}_{a,S}<\tau^{(r)}_{b,S}\}}.
\end{aligned}
\end{equation}
The expansion probability $F_{b,S}$ is defined with $a_S$ and $b_S$
interchanged. Among trajectories reaching $a_S$ first and by $T$, the distribution of contraction times, for $F_{a,S}(T)>0$, is
\begin{equation}\label{eq:conditional}
 G_{a,S}(t)=\frac{F_{a,S}(t)}{F_{a,S}(T)},\qquad 0\le t\le T.
\end{equation}
Here $\Prob$ denotes probability and $\mathbf1_E$ equals one when event $E$ occurs and zero otherwise. When at least one trajectory contracts, the simulated conditional fraction is $\widehat G_{a,S}(t)=\widehat F_{a,S}(t)/\widehat F_{a,S}(T)$ \eqref{eq:incidence}. The probability $F_{a,S}(T)$
measures how often contraction occurs; $G_{a,S}(t)$ describes its
timing within that selected group. Subsets recorded on the same
trajectory have dependent outcomes.

\begin{figure*}[htbp]\centering
\includegraphics[width=.96\textwidth]{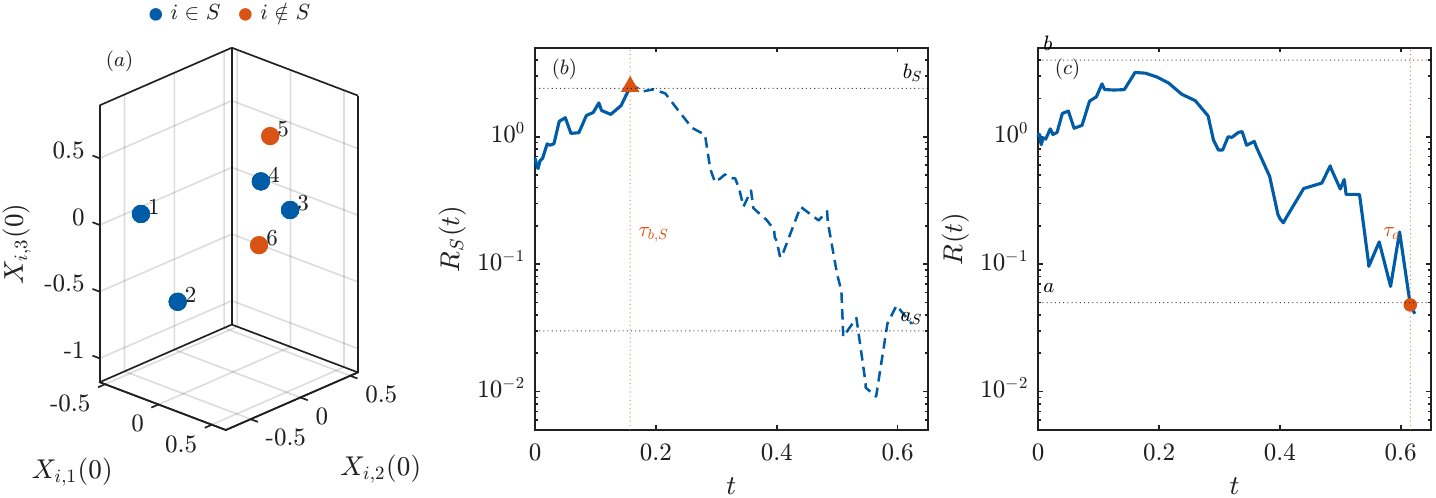}
\caption{A first-passage observation for $N=6$, $d=3$, and
$\kappa=5.6$. (a) Initial coordinates, with $S=\{1,2,3,4\}$ in blue.
(b) Subset spread $R_S$; the dashed segment continues after the first recorded expansion of the subset. (c) Whole-cloud spread $R$. Horizontal lines: the levels
\eqref{eq:levels}. Symbols: recorded first exits.}
\label{fig:observation}
\end{figure*}

In the example in Figure~\ref{fig:observation}, the spread of the four-particle subset reaches its upper detection level at time $0.1575$. Its spread subsequently falls below $a_S$; the whole cloud contracts at time $0.6159$. For the subset, the first recorded event remains expansion.
In the subset experiments,
the particle motion continues until all monitored groups have an
outcome or time $T$ is reached, allowing such later returns to be
observed. The plotted segments connect saved coordinates; event
detection uses the smaller integration steps described below.

\subsection{A common radial comparison}\label{sec:radial-theory}

At the collision set $X_i=X_j$,
the ratio $(X_i-X_j)/|X_i-X_j|^2$ is
assigned value zero. Whenever collision times have zero Lebesgue
measure, the choice of this finite value leaves the time integral
of the drift unchanged.

The whole-cloud spread $R$ \eqref{eq:R} vanishes precisely when
all $N$ particles coincide. From pairwise-distinct initial positions,
the locally Lipschitz coefficients of Eq.~\eqref{eq:particles}
give a unique strong solution until its first collision or escape
to infinity. Applying It\^o's formula to $R$ gives
\begin{equation}\label{eq:radial}
 dR=\delta_N\,dt+2\sqrt R\,dW,\qquad
 \delta_N=(N-1)\left(d-\frac\kappa2\right),
\end{equation}
where $W$ is a standard one-dimensional Brownian motion
\cite{FJ,FT}. The critical Bessel dimensions $\delta_N=2$ and $0$ of
this squared Bessel equation correspond to
\begin{equation}\label{eq:critical}
 \kappa_\star=2d-\frac4{N-1},\qquad
 \kappa_{\star\star}=2d.
\end{equation}
For $R(0)>0$, the behavior of the spread $R$ \eqref{eq:radial} at zero depends on $\delta_N$ as follows \cite{RY}:
\begin{itemize}
\item If $\delta_N\ge2$, or $\kappa\le\kappa_\star$, the
process remains positive. This includes $\delta_N=2$. The scalar
process can also start at zero, in which case it is positive at
every later time.
\item If $0<\delta_N<2$, or
$\kappa_\star<\kappa<\kappa_{\star\star}$, the process reaches
zero in finite time almost surely. Its usual nonnegative
continuation reflects instantaneously: it leaves zero without
waiting, returns repeatedly, and spends zero total time there.
\item If $\delta_N=0$, or $\kappa=\kappa_{\star\star}$, zero is
reached in finite time almost surely and is absorbing. For
$\delta_N<0$, zero is again reached in finite time almost surely;
Eq.~\eqref{eq:radial} is then used up to that time, since a
nonnegative continuation cannot satisfy its negative constant drift.
\end{itemize}

Interpreting an arrival of $R$ at zero as a total particle collision
requires the positions to remain defined and Eq.~\eqref{eq:radial}
to hold until that time. Continuing the particle positions through
the collision requires an additional construction. In particular,
the reflected 
continuation of $R_t$ does not specify how the particles themselves will be arranged after the collision.
Furthermore, at $\delta_N=0$, keeping all positions
equal would require a common motion in place of the independent
Brownian motions \eqref{eq:particles}.

Our observations use the positive levels \eqref{eq:levels}.
Reaching $a>0$ records a compact cloud and can have positive
probability even when $\delta_N\ge2$. To compare particle numbers
at the same radial drift, define the relative attraction strength
\begin{equation}\label{eq:xi}
 \xi=\frac{\kappa-\kappa_\star}
              {\kappa_{\star\star}-\kappa_\star},\qquad
 \delta_N=2(1-\xi).
\end{equation}
At fixed $\xi$, initial spread and observation levels, the scalar
first-passage laws are identical for all $N$ and $d$. Let
$V_a(t,r)$ be the probability that the solution of
Eq.~\eqref{eq:radial}, started from $r\in(a,b)$, reaches $a$
before $b$ and by time $t$. This probability satisfies
\begin{equation}\label{eq:pde}
\begin{gathered}
 \partial_t V_a=2r\,\partial_{rr}V_a+\delta_N\,\partial_r V_a,
 \qquad a<r<b,\quad t>0,\\
 V_a(t,a)=1,\qquad V_a(t,b)=0,\\
 V_a(0,r)=0\qquad(a<r<b).
\end{gathered}
\end{equation}
The conditional distribution of these arrival times is
\begin{equation}\label{eq:theory-conditional}
 G_a(t)=\frac{V_a(t,R(0))}{V_a(T,R(0))},\qquad 0\le t\le T.
\end{equation}
Identifying $V_a$ and $G_a$ with particle statistics requires
the particle motion to be defined throughout the observation.

In three dimensions this requirement follows from a condition on
every proper subset. For a group of $k<N$ particles, the internal
interaction and Brownian motion contribute the constant
\begin{equation}\label{eq:proper-dimensions}
 \delta_k=(k-1)\left(3-\frac{\kappa k}{2N}\right)
\end{equation}
to the drift of its spread. Suppose that $N\ge3$, the initial
positions are pairwise distinct, $0<a<R(0)<b<\infty$, and
$0<T<\infty$. If $\delta_k\ge2$ for every $2\le k<N$ 
then
the particle positions are uniquely defined as a strong solution of \eqref{eq:particles} up to $\min\{\tau_a,\tau_b,T\}$, with no pair collision on this interval. 
The whole-cloud spread $R$ satisfies \eqref{eq:radial}. Its probability of reaching $a$ before $b$ and by time $t$ is $V_a(t,R(0))$ from Problem~\eqref{eq:pde}. Among trajectories that reach $a$ first and by $T$, the probability of doing so by $t$ is $G_a(t)$ \eqref{eq:theory-conditional}.
The equivalent condition on $N$
and $\kappa$ is
\begin{equation}\label{eq:collision-range}
\begin{gathered}
 d=3,\quad N\ge3,\\
 0\le\kappa\le
 \min\left\{N,\frac{2N(3N-8)}{(N-1)(N-2)}\right\}.
\end{gathered}
\end{equation}
The proof is in Appendix~\ref{app:collision-control}. It uses local separation from particles outside the subset. This separation is obtained by localization, and the additional stopping time is removed by induction over the subset size. Taking \(a\downarrow0\) and \(b\uparrow\infty\) excludes proper-subset collisions before a possible total collision.
Each monitored
positive-level subset observation is determined before that time.
Condition~\eqref{eq:collision-range} includes
$0\le\kappa\le N$ for $N=3,4,5$ and the entire range
$0\le\kappa\le6$ for $N\ge6$. At fixed $\kappa$, the pair
attraction coefficient $\kappa/N$ is stronger for smaller $N$.
For $N=2$, a pair collision is a total collision, and the
positive-level observation is well defined for every
$\kappa\ge0$.

For the planar tests, $d=2$, $N=6$ and
$\kappa=3.2,3.6,4$. The two fixed initial configurations in
Figure~\ref{fig:subset-surroundings}(a) each have six distinct particle positions. For these initial positions we use the diffusion constructed by Fournier and Tardy
\cite[Proposition~2 and Sec.~11]{FT}. In their notation, $\theta$ is the attraction strength and $k_0$ is the smallest group size whose coincidence is excluded from the state space:
\begin{equation}\label{eq:planar-normalisation}
 \theta=\frac\kappa2,\qquad
 k_0=\left\lceil\frac{4N}{\kappa}\right\rceil=8,7,6,
\end{equation}
respectively. For $\kappa=3.2$ and $3.6$, the particle dynamics are defined for all $t\ge0$. For $\kappa=4$, all six particles meet in finite time with probability one. Each first-exit observation with a positive lower spread level ends before this total collision (Appendix~\ref{app:planar-starts}).

These existence conclusions are separate from uniqueness of a
specified continuation through collisions. Tardy's uniqueness
theorem \cite[Theorem~8]{Tardy2026}, for singular drift integrals
defined by truncation, excludes
\begin{equation}\label{eq:tardy-exception}
 \frac{4N}{\kappa}\in
 \left\{n-\frac{n-4}{2n-5}:n=4,5,\ldots\right\}.
\end{equation}
The test $N=6$, $\kappa=3.6$ belongs to this excluded set
($n=7$), while the Fournier--Tardy existence statement above
still applies. Their more detailed collision-sequence theorem
\cite[Theorem~5]{FT} assumes $\kappa\ge4$ and
$N>3\kappa/2$, beyond the three planar settings considered here.

For the three-dimensional couplings outside
\eqref{eq:collision-range} in Figure~\ref{fig:radial-reference},
we compare the simulated contraction fractions with the radial probability $V_a(t,R(0))$ from Problem~\eqref{eq:pde}. In the simulations we use the modified pair drift defined below.
\subsection{Numerical implementation and reference results}\label{sec:method}

For the pair displacement $z=X_i-X_j$, we use the bounded kernel
\begin{equation}\label{eq:kernel}
 K_\varepsilon(z)=\frac{z}{\max(|z|^2,\varepsilon^2)}
\end{equation}
in the pair drift $-(\kappa/N)K_\varepsilon(z)$ of the free-space simulations \cite{CPC}. For modification radius $\varepsilon>0$, this drift agrees with the logarithmic pair drift \eqref{eq:particles} for
pair separations at least $\varepsilon$ and is linear below that
radius. The resulting correction to the drift of the whole-cloud spread $R$ is
\begin{equation}\label{eq:defect}
 D_\varepsilon=\frac\kappa N\sum_{i<j}
 \left(1-\frac{|X_i-X_j|^2}
 {\max(|X_i-X_j|^2,\varepsilon^2)}\right)\ge0,
\end{equation}
so that the drift \eqref{eq:radial} becomes
$\delta_N+D_\varepsilon$. Close-pair drift modification therefore
weakens the instantaneous inward radial drift. Its effect on measured
probabilities and shapes is assessed by refinement comparisons.

We integrate the particle positions with an adaptive step of duration $h$. At refinement level $\ell$ we multiply the basic bounds on $h$ for the drift and for boundary detection by $2^{-\ell}$. Unless
specified otherwise, $\ell=2$ is used; the $\ell=3$ comparisons use
the same Brownian increments subdivided into smaller increments.
We record contraction or expansion at the end of a step when, respectively,
\begin{equation}\label{eq:detector}
 \sqrt{R_S}\le\sqrt{a_S}+0.4\sqrt h,
 \qquad
 \sqrt{R_S}\ge\sqrt{b_S}-0.4\sqrt h.
\end{equation}
During a step of duration $h$, the spread $R_S$ can cross either level and return to $(a_S,b_S)$ before the step ends. To account approximately for these crossings, we shift the two detection levels inward by $0.4\sqrt h$ in the variable $\sqrt{R_S}$. Contraction can therefore be recorded with $R_S>a_S$ at the step endpoint, and expansion with $R_S<b_S$.
\begin{figure*}[htbp]\centering
\includegraphics[width=.86\textwidth]{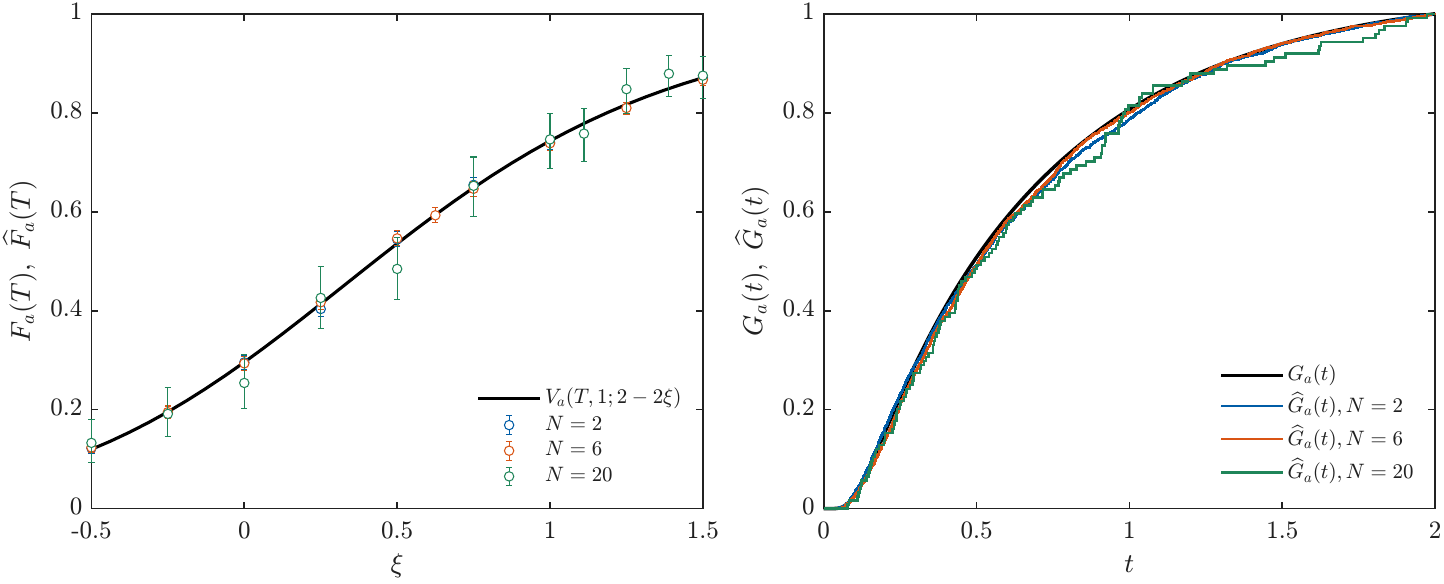}
\caption{Whole-cloud contraction probability $F_a(t)$ \eqref{eq:incidence} and conditional distribution of contraction times $G_a(t)$ \eqref{eq:conditional}, for $d=3$, $R(0)=1$. Symbols and colored curves are estimates from simulations. Black curves are the predictions $V_a(t,1)$ from Problem~\eqref{eq:pde} and $G_a(t)$ from \eqref{eq:theory-conditional}. The times are compared at $\xi=1/2$.}
\label{fig:radial-reference}
\end{figure*}

In Figure~\ref{fig:radial-reference}, $N=2,6,20$ particles are compared
using $M=4096,4096,256$ trajectories per coupling. The radii are
$\varepsilon=0.0224,0.0100,0.00513$, respectively. The error bars are
pointwise $95\%$ binomial intervals. Halving the step limits changes
the contraction fractions by at most $0.0017$, $0.0012$, and $0.0039$
over the plotted couplings. At $\xi=1/2$, the $N=6$ contraction
fraction is $2237/4096=0.546$, with interval $[0.531,0.561]$, compared
with $V_a(T,1)=0.536$. The conditional time distributions also follow
the common prediction \eqref{eq:theory-conditional}.
For $N=2$, the separation is $|X_1-X_2|=2\sqrt R$. While $R\ge a$, the separation is at least $2\sqrt a>\varepsilon$, so the modified pair drift \eqref{eq:kernel} equals the logarithmic pair drift \eqref{eq:particles}.
With more particles,
individual pair separations can fall below $\varepsilon$ while the
total spread remains above $a$.

\section{Contraction of a designated subset}
\label{sec:subsets}

The particles surrounding a designated group exert different drifts on
its members. Their contribution to the group's second moment was
analyzed by Zhelezov and Fatkullin~\cite[Sec.~2.4]{ZF}, including
the dependence on the distances and directions of outside particles.
We ask how the surrounding particles affect the probability that a designated group $S$ contracts by time $T$, $F_{a,S}(T)$ \eqref{eq:incidence}, and the distribution of contraction times among those trajectories, $G_{a,S}(t)$ \eqref{eq:conditional}.
We first compare simulations of $S$ in a six-particle cloud with the prediction for $S$ in isolation, keeping the internal coupling, initial subset spread and observation levels fixed. We then simulate all six particles from two initial configurations. The members of $S$ start at the same positions in both; each outside particle starts on the same ray from the subset center, at its original distance or at $1.7$ times that distance.
\subsection{An embedded group and its isolated reference}

Consider the first $k$ particle labels, $S=\{1,\ldots,k\}$, inside a
six-particle cloud. The spread $R_S$ \eqref{eq:spread} is
observed at its own levels $a_S,b_S$ \eqref{eq:levels}. Each
group retains its first-exit record while the particle calculation
continues for the remaining groups.
An isolated reference is obtained by removing the outside particles
while keeping the pair coefficient $\kappa/N$, the initial spread,
and the observation levels. Pairing the singular internal drift in
It\^o's formula gives the constant spread drift
\cite{FJ,ZF}
\begin{equation}\label{eq:subset-delta}
 \delta_k=(k-1)\left(d-\frac{\kappa k}{2N}\right).
\end{equation}
The reference contraction probability and conditional time
distribution are therefore
\begin{equation}\label{eq:subset-reference}
 \begin{aligned}
 F_{a,S}^{(0)}(t)&=V_{a_S}(t,R_S(0)),\\
 G_{a,S}^{(0)}(t)&=\frac{F_{a,S}^{(0)}(t)}{F_{a,S}^{(0)}(T)},
 \end{aligned}
\end{equation}
where Problem~\eqref{eq:pde} uses drift $\delta_k$ and levels
$a_S,b_S$. The simulations use the modified kernel
\eqref{eq:kernel}; the isolated reference uses the singular kernel.
Their difference thus includes both the surrounding drift and the
change in internal drift at separations below $\varepsilon$.

\begin{figure*}[htbp]
\centering
\includegraphics[width=.86\textwidth]{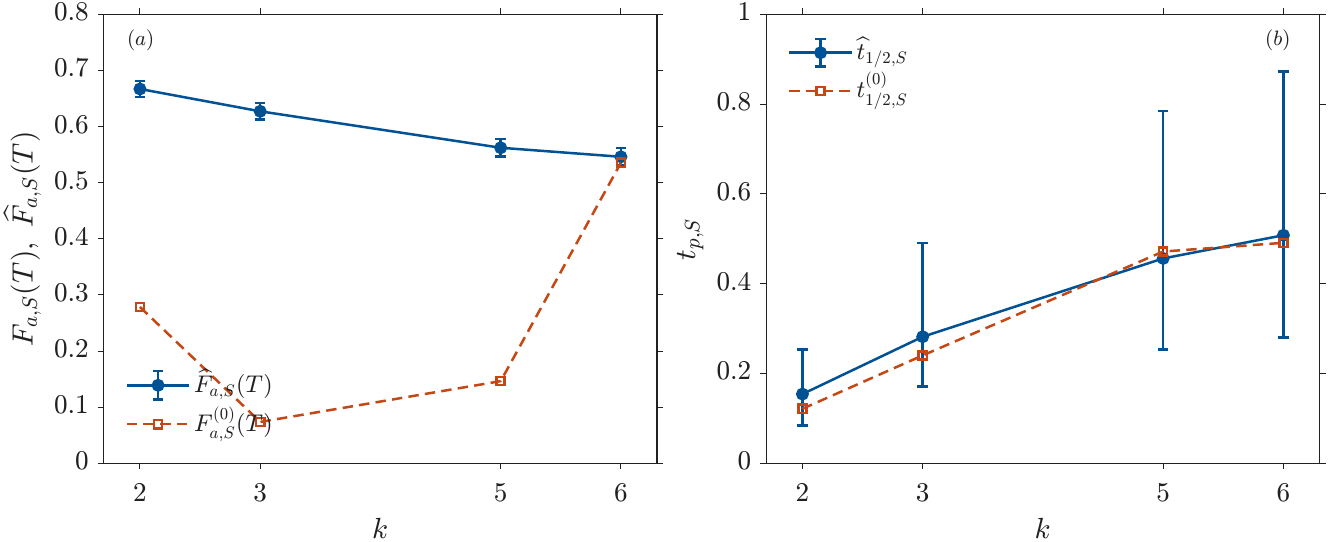}
\caption{Designated groups in Table~\ref{tab:subset-settings}. (a) Simulated contraction fraction $\widehat F_{a,S}(T)$ \eqref{eq:incidence}, with pointwise $95\%$ binomial intervals. (b) Conditional median $t_{1/2,S}$ and quartiles $t_{1/4,S},t_{3/4,S}$ \eqref{eq:subset-quantiles}. Squares are predictions for the isolated group with internal coupling $\kappa/N$ \eqref{eq:subset-reference}. Straight segments join integer group sizes $k$.}
\label{fig:subset-reference}
\end{figure*}

We simulated $M=4096$ independent trajectories of $N=6$ particles in $d=3$ dimensions, with $R(0)=1$, $\kappa=5.6$, $T=2$, $\varepsilon=0.01$ and refinement level $\ell=2$ \cite{CPC}. For each trajectory we recorded the outcome for each of the four groups listed in Table~\ref{tab:subset-settings}. The estimates in Figure~\ref{fig:subset-reference} are therefore statistically dependent across group sizes $k$.
\begin{table}[htbp]
\centering
\caption{Initial subset spread $R_S(0)$ \eqref{eq:spread} and observation levels $a_S,b_S$ \eqref{eq:levels} for Figure~\ref{fig:subset-reference}.}
\label{tab:subset-settings}
\begin{tabular}{c|rrrr}
 $k$&2&3&5&6\\\hline
 $R_S(0)$&0.22108&0.52645&0.94918&1\\
 $a_S$&0.01&0.02&0.04&0.05\\
 $b_S$&0.8&1.6&3.2&4
\end{tabular}
\end{table}

For the triplet, $k=3$, the simulated contraction fraction is
$2569/4096=0.627$, with pointwise 95\% binomial interval
$[0.612,0.642]$, whereas the isolated probability is $0.074$.
The embedded-group fraction therefore greatly exceeds the isolated
reference for this finite-size contraction. For the whole cloud,
$k=6$, the fractions are $0.546$ and $0.536$; the reference lies
within the simulation interval $[0.531,0.561]$. Comparing different
$k$ also changes the initial spreads and levels in
Table~\ref{tab:subset-settings}.

The conditional median describes when the contracting realizations
reach $a_S$. More generally, the conditional quantile at probability
$p$ is
\begin{equation}\label{eq:subset-quantiles}
 t_{p,S}=\inf\{t\in[0,T]:G_{a,S}(t)\ge p\},\qquad 0<p<1.
\end{equation}
Sample quantiles use interpolation between adjacent ordered
contraction times. For both $k=3$ and $k=5$, the simulated contraction fraction $\widehat F_{a,S}(T)$ \eqref{eq:incidence} exceeds the isolated probability $F_{a,S}^{(0)}(T)$ \eqref{eq:subset-reference}: $0.627$ versus $0.074$ and $0.562$ versus $0.146$, respectively. Of the 2569 triplets that contracted by $T$, half reached $a_S$ by time $0.282$. For the isolated triplet the conditional median $t_{1/2,S}$ \eqref{eq:subset-quantiles} is earlier, $0.240$. For $k=5$ the ordering is reversed: the simulated median is $0.456$ and the isolated median is $0.472$.
\subsection{Changing the surrounding configuration}

\begin{figure*}[htbp]
\centering
\includegraphics[width=.85\textwidth]{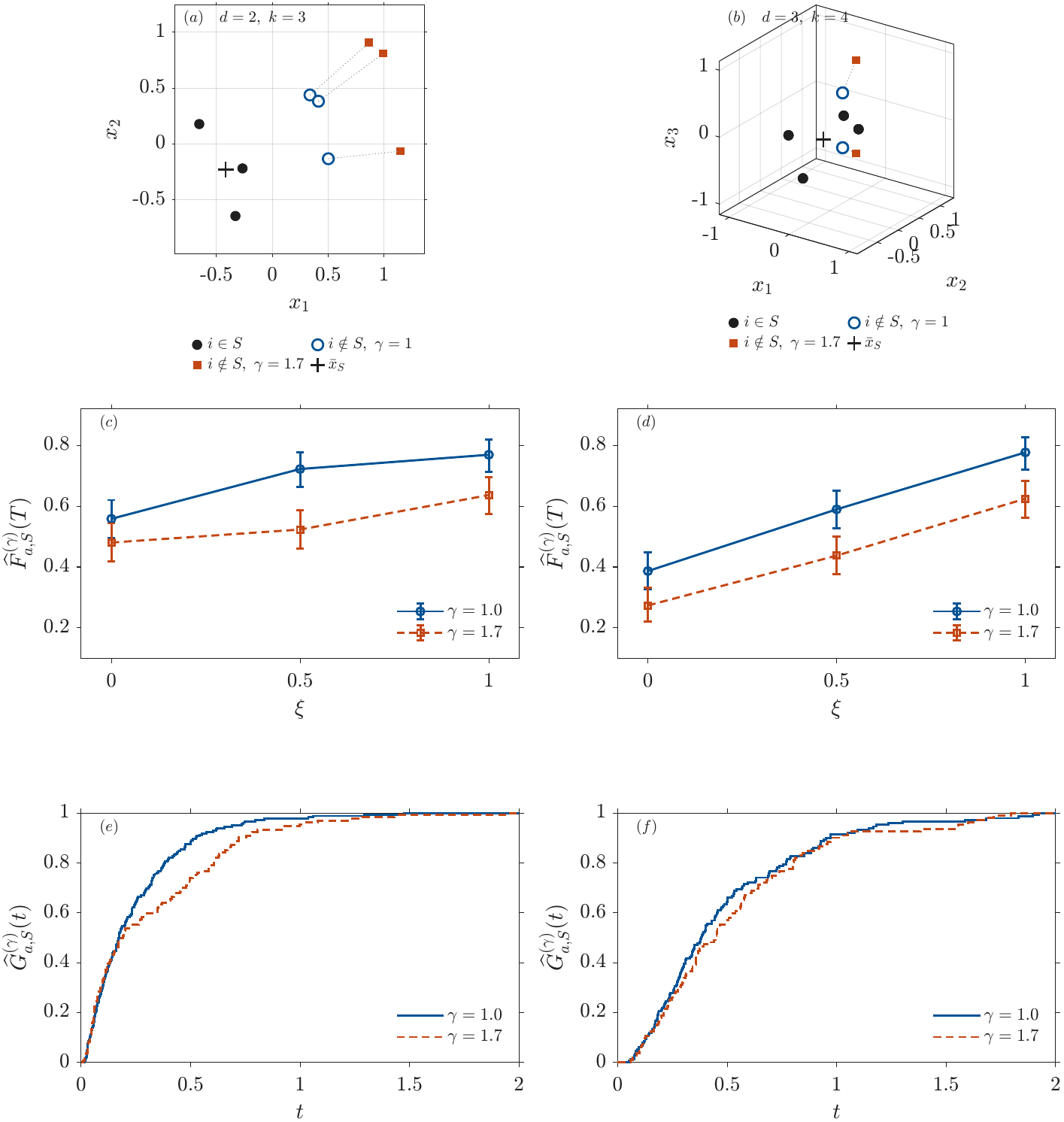}
\caption{Surrounding-position comparison \eqref{eq:subset-geometry}.
Columns: $(d,k)=(2,3)$ and $(3,4)$, with $N=6$.
(a,b) Initial positions; each dotted segment joins the two initial positions of one outside particle ($\gamma=1,1.7$). (c,d) Contraction fractions $\widehat F_{a,S}(T)$ \eqref{eq:incidence}, with
pointwise 95\% binomial intervals. (e,f) Conditional contraction-time distributions $G_{a,S}(t)$
\eqref{eq:conditional} at $\xi=1/2$.}
\label{fig:subset-surroundings}
\end{figure*}

We now keep the designated initial positions fixed and increase the
distances of the outside particles from the group's center. Write
$x_i=X_i(0)$ and $\bar x_S=k^{-1}\sum_{i\in S}x_i$. The two
configurations are
\begin{equation}\label{eq:subset-geometry}
 x_i^{(\gamma)}=
 \begin{cases}
 x_i,&i\in S,\\
 \bar x_S+\gamma(x_i-\bar x_S),&i\notin S,
 \end{cases}
 \qquad\gamma=1,\ 1.7.
\end{equation}
The coordinates used in two and three dimensions are shown in
Figures~\ref{fig:subset-surroundings}(a,b), for $(d,k)=(2,3)$ and
$(3,4)$. The original configurations have $R(0)=1$ and
$R_S(0)=0.2129$ and $0.6500$, respectively. Equation
\eqref{eq:subset-geometry} preserves these subset spreads and gives
whole-cloud spreads $2.4876$ and $1.6615$. The transformed positions
are used directly, at the same interaction strength and observation
levels. The superscript $\gamma$ on the plotted fractions identifies
the initial configuration \eqref{eq:subset-geometry}.

The couplings are $\kappa=3.2,3.6,4$ for $d=2$ and
$5.2,5.6,6$ for $d=3$, corresponding to $\xi=0,1/2,1$ in
Eq.~\eqref{eq:xi}. Each setting uses $256$ completed realizations,
$\varepsilon=0.01$, $\ell=2$, and independent Brownian paths for
the two initial configurations. The estimated contraction fraction
$\widehat F_{a,S}(T)$ \eqref{eq:incidence} is lower at $\gamma=1.7$
than at $\gamma=1$ in all six settings. The pointwise $95\%$ intervals
for the fraction at $\gamma=1.7$ minus the fraction at $\gamma=1$ exclude zero in four settings; the intervals at
$\xi=0$ include zero in both dimensions. At $\xi=1/2$, these differences are $-0.200$ for the planar triplet and $-0.152$ for the three-dimensional quartet, with respective pointwise $95\%$ intervals $[-0.332,-0.060]$ and $[-0.292,-0.009]$ [Figure~\ref{fig:subset-surroundings}(c,d)]. The corresponding conditional medians $t_{1/2,S}$ \eqref{eq:subset-quantiles} increase
from $0.173$ to $0.187$ and from $0.380$ to $0.448$; the complete
conditional distributions are shown in
Figure~\ref{fig:subset-surroundings}(e,f).

The outside contribution to the drift of the subset spread
$R_S$ \eqref{eq:spread} gives a physical interpretation of these
probability changes. For the singular kernel this contribution is
\cite{FJ,ZF}
\begin{equation}\label{eq:outside-subset}
 D_S^{\rm out}(X)=-\frac{\kappa}{N}
 \sum_{i\in S}(X_i-\bar X_S)\cdot
 \sum_{j\notin S}\frac{X_i-X_j}{|X_i-X_j|^2}.
\end{equation}
The correction for a pair and its distance--orientation approximation
appear in Ref.~\cite[Eqs.~(2.33)--(2.38)]{ZF}. A negative value of
$D_S^{\rm out}$ represents compression. 
The smallest initial separation between
a subset particle and an outside particle is approximately $0.360$,
which exceeds the modification radius $\varepsilon=0.01$.
The modified kernel $K_\varepsilon$ \eqref{eq:kernel} therefore
gives the same initial values of $D_S^{\rm out}$.

A spatially uniform outside drift translates the subset. Its
spatial variation changes the spread. For an outside particle at
distance $\rho=|X_j-\bar X_S|$ from the subset center, the drift
gradient is of order $\kappa/(N\rho^2)$ and has trace
\begin{equation}\label{eq:outside-gradient}
 \left.\operatorname{tr}\nabla_x
 \left[-\frac{\kappa}{N}\frac{x-X_j}{|x-X_j|^2}\right]
 \right|_{x=\bar X_S}
 =-\frac{\kappa(d-2)}{N\rho^2}.
\end{equation}
For a subset whose extent is small compared with $\rho$, the drift from one outside particle stretches the subset along the line to that particle and compresses it in each perpendicular direction. In an initially isotropic planar subset, the two changes cancel to leading order in the spread drift. In three dimensions, compression in two directions exceeds stretching in one. For an elongated planar subset the sign depends on its orientation.

For the initial positions in Figure~\ref{fig:subset-surroundings}(a,b), we evaluated $D_S^{\rm out}(X(0))$ \eqref{eq:outside-subset} directly. At $\xi=1/2$, increasing the outside distances by a factor of $1.7$ changed this contribution from $-0.429$ to $-0.172$ for the planar triplet and from $-3.214$ to $-1.424$ for the three-dimensional quartet. Thus moving the surrounding particles farther away weakened their initial tendency to compress the subset. In the same simulations, the fraction contracting by $T=2$ fell from $0.723$ to $0.523$ and from $0.590$ to $0.438$, respectively [Figure~\ref{fig:subset-surroundings}(c,d)]. The decrease in $\widehat F_{a,S}(T)$ \eqref{eq:incidence} is consistent with the weaker initial compression.
\section{Shape during contraction and expansion}\label{sec:geometry}

\subsection{Principal directions and individual configurations}

The spread $R$ \eqref{eq:R} measures the overall size of a cloud.
Two clouds with the same $R$ can have different shapes: one may have
comparable extents in all directions, whereas the other is elongated
or nearly planar. To distinguish these possibilities, we use the
gyration tensor of the positions relative to the center of mass,
\begin{equation}\label{eq:shape}
 y_i=X_i-\bar X,\qquad
 Q=\frac{1}{N}\sum_{i=1}^N y_i y_i^{\mathsf T},\qquad
 \operatorname{tr}Q=\frac{2R}{N}.
\end{equation}
Here $\operatorname{tr}Q$ is the sum of the diagonal entries of $Q$, and the superscript $\mathsf T$ denotes transposition. The eigenvectors of $Q$ give the principal directions of the cloud, and its
ordered eigenvalues $\lambda_1\ge\cdots\ge\lambda_d\ge0$ give the
mean-square extents along those directions. The normalized tensor and
its eigenvalue fractions describe shape independently of size:
\begin{equation}\label{eq:eigenfractions}
 \widehat Q=\frac{Q}{\operatorname{tr}Q},\qquad
 q_j=\frac{\lambda_j}{\operatorname{tr}Q},\qquad
 \sum_{j=1}^d q_j=1.
\end{equation}
Equal fractions correspond to equal principal extents. Their departure
from equality is measured by the relative anisotropy
\cite{AronovitzNelson,RudnickGaspari,WhitmerLuijten2011},
\begin{equation}\label{eq:anisotropy}
 \mathcal A=\frac{d\operatorname{tr}(\widehat Q^2)-1}{d-1}
 =\frac{d\sum_{j=1}^d q_j^2-1}{d-1},
 \qquad 0\le\mathcal A\le1.
\end{equation}
We have $\mathcal A=0$ for equal principal extents and $\mathcal A=1$
for a collinear configuration. We denote the initial value by
$\mathcal A_0$. All shape simulations discussed below have $d=3$.

\begin{figure*}[htbp]\centering
\includegraphics[width=.96\textwidth]{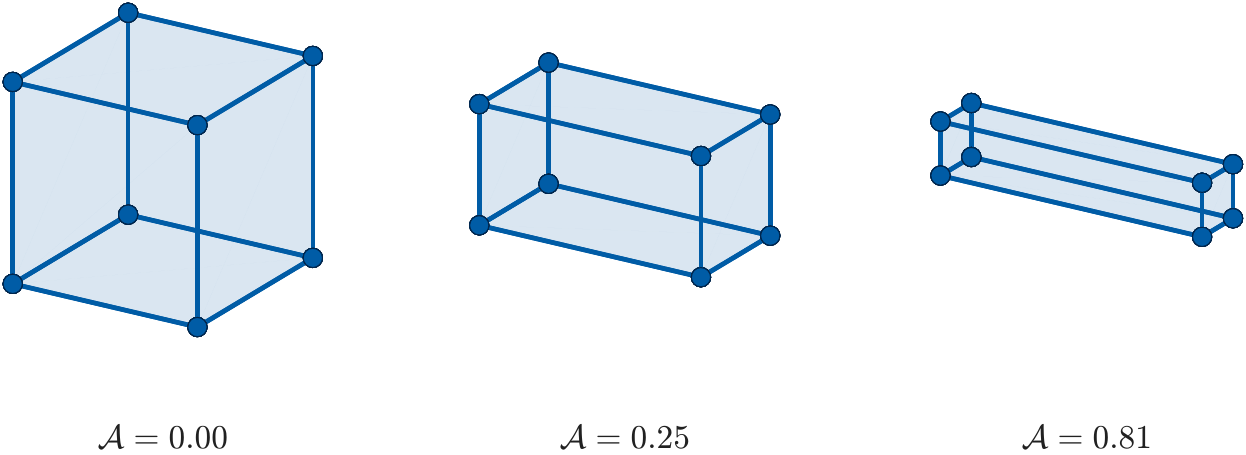}
\caption{Relative anisotropy $\mathcal A$
\eqref{eq:anisotropy}: eight equal-weight particles at the vertices
of three rectangular boxes with $R=1$. Edges show the geometry.
The coordinate scale is common to all panels.}
\label{fig:anisotropy-examples}
\end{figure*}

For a configuration of positive spread in three dimensions,
\begin{equation}\label{eq:zero-anisotropy}
 \mathcal A=0\quad\Longleftrightarrow\quad
 Q=\frac{\operatorname{tr}Q}{3}\,\Id.
\end{equation}
Here $\Id$ is the identity matrix. Thus zero anisotropy means equal principal second moments.
Equal-weight particles at the vertices of all five regular Platonic
solids satisfy Eq.~\eqref{eq:zero-anisotropy}. More generally, any
equal-weight arrangement invariant under the rotations of a regular
tetrahedron, cube, or icosahedron has this property. The same
second-moment condition applies to spherically symmetric mass
distributions. Irregular particle configurations can also satisfy it,
when their three principal mean-square extents are equal.
In Figure~\ref{fig:anisotropy-examples} we compare a cube with two stretched configurations, each with $N=8$ equal-weight particles at its vertices and $R=1$. Their anisotropies
are $0$, $0.25$, and $0.81$. Only their relative principal extents
are changed. The edges show the arrangement of the vertices, and
all panels use the same coordinate scale.

\begin{figure*}[htbp]\centering
\includegraphics[width=.85\textwidth]{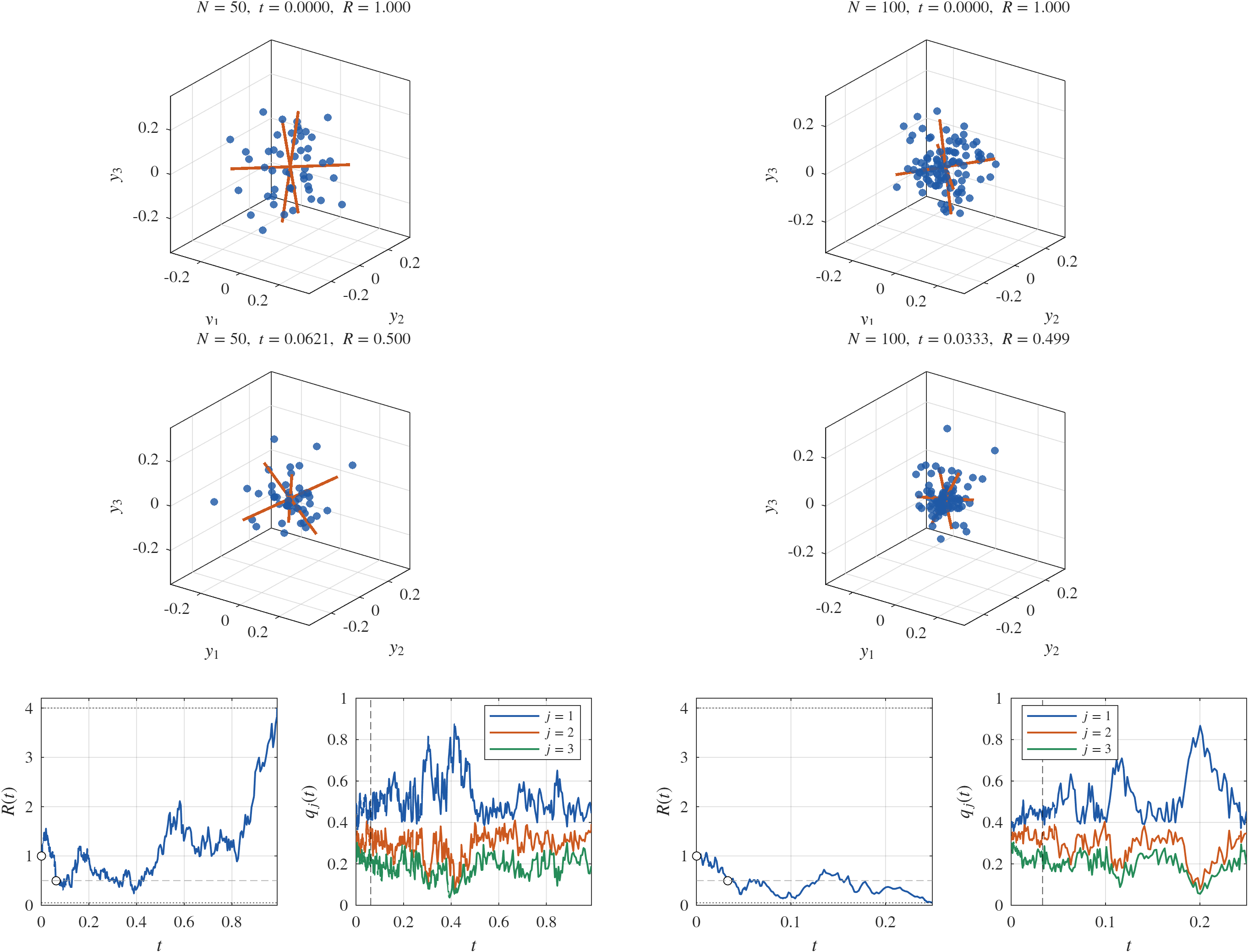}
\caption{Cloud configurations and principal directions
\eqref{eq:shape} for $N=50$ (left) and $N=100$ (right), at $\xi=1/2$
\eqref{eq:xi}. Top: initial positions. Middle: first saved positions
with $R\le R_0/2$. Bottom: histories of $R(t)$ \eqref{eq:R}
and $q_j(t)$ \eqref{eq:eigenfractions}, until the first recorded contraction or expansion. Symbols mark the times of the configurations shown above.}
\label{fig:shape-paths}
\end{figure*}

In Figure~\ref{fig:shape-paths}, the initial configurations of $N=50$
and $N=100$ particles are compared with configurations reached during
contraction. Each has $R_0=1$, and the coupling is
$\kappa=6-2/(N-1)$, corresponding to $\xi=1/2$ \eqref{eq:xi}.
The centered coordinates retain their physical scale; the limits of
the initial and later panels are identical for each $N$. The orange
segments have half-length $2.5\sqrt{\lambda_j}$, so their directions
and relative lengths display the tensor $Q$. The later configuration
is the first saved one with $R\le R_0/2$, before either contraction at $a$ or expansion at $b$ is recorded, and by $T=2$. Among the trajectories reaching half their initial spread, the
lowest-index trajectory is shown for each $N$.

Between the two displayed configurations, the spread $R$
\eqref{eq:R} decreases from $1$ to approximately $1/2$ in both
examples. The subsequent histories differ: the $N=50$ trajectory
reaches the upper level $b=4$, whereas the $N=100$ trajectory
reaches the lower level $a=0.05$. Between the initial configuration and the first recorded crossing of half spread,
the largest eigenvalue fraction $q_1$ for $N=50$ decreases
from $0.486$ to $0.421$; for $N=100$, it increases from $0.376$ to
$0.445$. The histories below the configurations show further changes
of the principal extents. In particular, an increasing $q_1$ means
that the longest direction accounts for a larger fraction of the
size. Its absolute mean-square extent is
\begin{equation}\label{eq:absolute-extent}
 \lambda_1(t)=\frac{2R(t)}{N}\,q_1(t),
\end{equation}
which can decrease while $q_1$ increases.

\subsection{Anisotropy at a common degree of contraction}

To compare shapes at the same degree of contraction, we use the first
saved configuration with $R\le R_0/2$ on each trajectory. A trajectory contributes to the mean only if this configuration occurs by $T=2$ and before either contraction at $a=0.05$ or expansion at $b=4$ is recorded for the whole cloud.
The numerical observation slightly overshoots
$R_0/2$: in the original ensembles at $\xi=1/2$, the median value
of $R_0/2-R$ is below $5\times10^{-4}$ for both particle numbers.

For $N=50$ and $N=100$ we chose one set of initial positions for each particle number. From those positions we simulated $M=256$ independent Brownian trajectories at each of the three attraction strengths corresponding to $\xi=0,1/2,1$ \eqref{eq:xi}.
We use refinement level $\ell=2$ and the
interaction radii $\varepsilon=0.00319$ for $N=50$ and $0.00225$ for
$N=100$. If $m$ trajectories reach half their initial spread at recorded times
$t_{1/2}^{(r)}$, the displayed mean is
\begin{equation}\label{eq:halfspread-mean}
 \overline{\mathcal A}_{1/2}
 =\frac1m\sum_{r=1}^m\mathcal A_r(t_{1/2}^{(r)}).
\end{equation}

\begin{figure*}[htbp]\centering
\includegraphics[width=.85\textwidth]{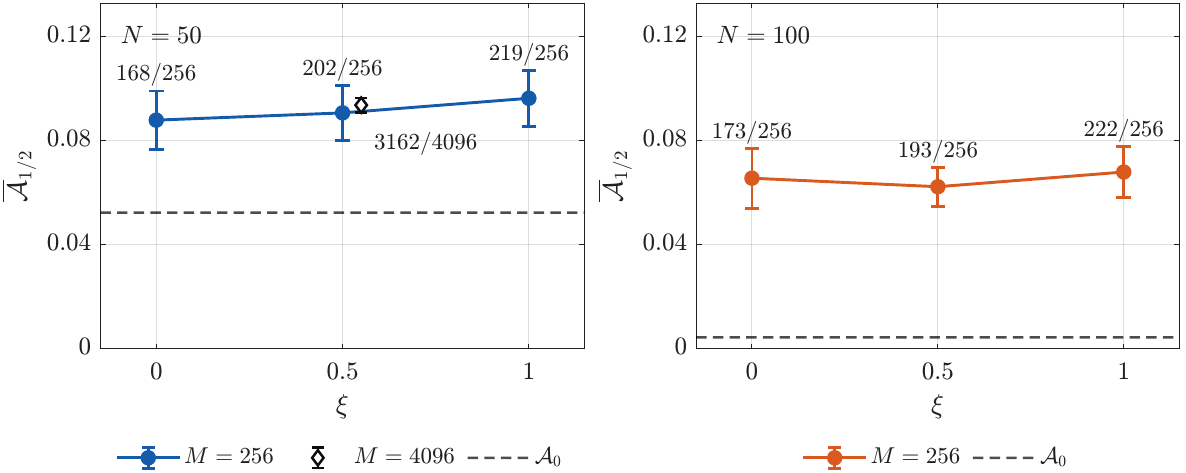}
\caption{Mean relative anisotropy $\overline{\mathcal A}_{1/2}$ \eqref{eq:halfspread-mean} at the first recorded step with $R\le R_0/2$. Of $M$ trajectories started, $m$ reached this level during observation (labels $m/M$). The means and pointwise $95\%$ confidence intervals use these $m$ trajectories. Dashed lines mark $\mathcal A_0$. The open diamond is the independent estimate for $N=50$, $\xi=1/2$, displaced horizontally for visibility.}
\label{fig:shape-ensemble}
\end{figure*}

The mean anisotropy exceeds its initial value at every tested coupling
in Figure~\ref{fig:shape-ensemble}. For $N=50$ at $\xi=1/2$, we obtain $\overline{\mathcal A}_{1/2}=0.09079$, with 95\% interval
$[0.08022,0.10135]$, compared with $\mathcal A_0=0.05245$. For $N=100$, the mean at half the initial spread is $0.06239$ ($95\%$ interval $[0.05496,0.06982]$), compared with $\mathcal A_0=0.00449$. Of the 256 trajectories at each particle number, 202 reached half the initial spread for $N=50$ and 193 for $N=100$.
Both clouds therefore become more unequal in their principal
extents, on average, during contraction to this stage. The individual eigenvalue fractions \eqref{eq:eigenfractions} distinguish the changes along the principal directions: for $N=50$, the
median $q_1$ changes only from its initial value $0.486$ to $0.492$,
while the mean $q_3$ decreases from $0.251$ to $0.192$.

At $\xi=1/2$ we repeated the simulations with matched Brownian increments, increasing the refinement level from $\ell=2$ to $\ell=3$ or, separately, reducing the modification radius to $\varepsilon/2$ or $\varepsilon/4$ at $\ell=2$. In every calculation the same 202 paths for $N=50$ and the same 193 for $N=100$ reached half the initial spread. Each change in numerical parameters altered $\overline{\mathcal A}_{1/2}$ by less than $0.00032$. The 50-particle and 100-particle clouds began with different anisotropies, $0.05245$ and $0.00449$, so comparisons across particle numbers also involve a change in initial shape.
Of $4096$ independent trajectories started from the same
$N=50$ particle positions at $\xi=1/2$, $3162$ reached $R_0/2$.
From their coordinates at the first recorded step with $R\le R_0/2$ we obtain
$\overline{\mathcal A}_{1/2}=0.09377$, with pointwise $95\%$
interval $[0.09103,0.09652]$ (Figure~\ref{fig:shape-ensemble}).
Both estimates of $\overline{\mathcal A}_{1/2}$ exceed the initial anisotropy $\mathcal A_0=0.05245$.

At the same coupling $\kappa=6-2/49$, the radial theory predicts
the probability of reaching the smaller level $a=0.05$ before $b=4$
and by $T=2$. Starting from $R_0=1$, Problem~\eqref{eq:pde} gives
$V_a(T,1)=0.5356$. Of 512 simulated trajectories, 313 reached $a$ first and by $T$, giving a fraction of $0.6113$. To check its difference from the prediction, we repeated the calculation on the independent sample of 4096 paths described above. The fraction was $2230/4096=0.5444$, with $95\%$ confidence interval $[0.5291,0.5596]$.

The 4096 paths were calculated at refinement level $\ell=2$. To assess the time resolution, we repeated the first 1024 of them at $\ell=3$ and the first 512 also at $\ell=4$, using the same Brownian realizations. At $\ell=4$ every refinement-dependent bound on the step $h$ is one quarter of its value at $\ell=2$. Of the 1024 trajectories simulated at both $\ell=2$ and $\ell=3$, the same 534 contracted at both levels. Of the 512 simulated at $\ell=2,3,4$, the same 275 contracted at each level. Refinement changed no contraction decision on any trajectory tested. The estimated change in contraction probability was zero, with conservative $95\%$ intervals of $\pm0.0049$ between $\ell=2$ and $\ell=3$, and $\pm0.0097$ for either comparison with $\ell=4$, obtained from Wilson bounds for the probabilities of gaining and losing a contraction.

As a separate check, we recorded the change in spread $R$ \eqref{eq:R} up to time $\tau$, when contraction at $a$ or expansion at $b$ was recorded, or $T$ if neither occurred. We numerically integrated the drift and Brownian terms of \eqref{eq:radial}, including the additional drift $D_\varepsilon$ \eqref{eq:defect}, and evaluated the residual
\begin{equation}\label{eq:radial-residual}
\begin{aligned}
 R(\tau)-R(0)
 &-\int_0^\tau[\delta_N+D_\varepsilon(X(t))]\,dt\\
 &-\int_0^\tau 2\sqrt{R(t)}\,dW(t).
\end{aligned}
\end{equation}
At $\ell=2$ the mean integrated drift correction $\int_0^\tau D_\varepsilon(X(t))\,dt$ was $0.00097$. The mean residual \eqref{eq:radial-residual} was $-0.00122$, with $95\%$ interval $[-0.00202,-0.00042]$. Thus the sum of the two numerical integrals in \eqref{eq:radial-residual} slightly exceeded the observed change in spread on average. At $\ell=4$, the mean residual over $512$ trajectories was $-0.00070$, with $95\%$ interval $[-0.00177,0.00036]$.
\subsection{Anisotropy in an expanding cloud}

Contraction and increasing anisotropy are distinct features of the
motion. To examine their relation, we compare $N=50$ particles at
$\kappa=5.2$ with the same initial configuration at $\kappa=0$.
At $\kappa=0$ the particles undergo independent Brownian motion. Each setting
has $M=256$ trajectories, and corresponding trajectories at the two
couplings use the same Brownian increments. The initial spread is
$R_0=1$, and $\mathcal A_0=0.05245$.

We record anisotropy until the spread $R$ reaches either observation level or the time $T=2$ is reached. For trajectory $r$ let $\tau_r$ denote this stopping time. At each $t$ we use the current anisotropy if $t<\tau_r$ and the last recorded value otherwise:
\begin{equation}\label{eq:shape-observation}
 \tau=\min(\tau_a,\tau_b,T),\qquad
 \overline{\mathcal A}(t)=\frac1M\sum_{r=1}^M
       \mathcal A_r(\min\{t,\tau_r\}).
\end{equation}
For the mean spread we likewise average $R_r(\min\{t,\tau_r\})$ over all $M$ trajectories.
\begin{figure*}[htbp]\centering
\includegraphics[width=\textwidth]{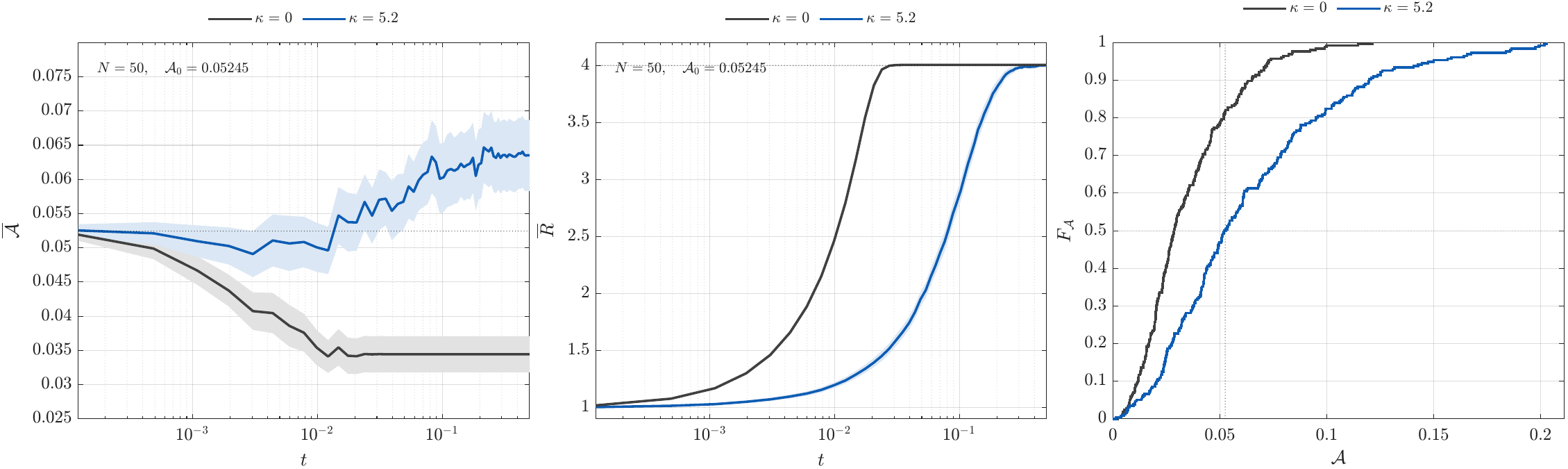}
\caption{Expansion of $N=50$ particles, $M=256$ trajectories per coupling. Left and middle: mean anisotropy $\overline{\mathcal A}(t)$ and mean whole-cloud spread, with each trajectory observed up to $\min\{t,\tau_r\}$ \eqref{eq:shape-observation}. Right: distribution $F_{\mathcal A}$ \eqref{eq:shape-cdf} of anisotropy at first recorded arrival at $b=4$. Bands are pointwise $95\%$ intervals; dotted lines mark $\mathcal A_0$ and $b$.}
\label{fig:expanding-shape}
\end{figure*}

All $256$ trajectories reach the outer level $b=4$ at each coupling.
Nevertheless, attraction increases their terminal mean anisotropy
from $0.03445$ to $0.06350$ (Figure~\ref{fig:expanding-shape}). The
paired difference is $0.02904$, with 95\% interval
$[0.02332,0.03477]$. At $\kappa=5.2$, the terminal mean also exceeds
the initial value by $0.01105$, with interval $[0.00586,0.01624]$.
Attraction slows expansion: the median exit time increases from
$0.0202$ to $0.1475$. Shape therefore evolves for a longer time
before the outer level is reached.

At the common observation time $t=0.01221$, all $256$ matched pairs
were still under observation. The mean anisotropy
$\overline{\mathcal A}(t)$ \eqref{eq:shape-observation} was $0.04962$
with attraction ($\kappa=5.2$) and $0.03412$ without attraction
($\kappa=0$). The mean paired difference was $0.01550$, with pointwise
$95\%$ interval $[0.01378,0.01723]$. Both means were below the initial
value $\mathcal A_0=0.05245$, but the attracting clouds retained more
of their initial anisotropy.

The sample cumulative distribution of terminal anisotropy is
\begin{equation}\label{eq:shape-cdf}
 F_{\mathcal A}(\alpha)=\frac1M\sum_{r=1}^M
       \mathbf1\{\mathcal A_r(\tau_r)\le\alpha\},
 \qquad 0\le\alpha\le1.
\end{equation}
At $\kappa=5.2$, the median is
$0.05236$, close to $\mathcal A_0$, and $128$ of the $256$
trajectories end above $\mathcal A_0$. These terminal anisotropies are compared at the same spread threshold $b=4$.

We also compared $\kappa=0$ and $5.2$ for a second initial configuration of the same $N=50$ particles. Starting with the centered coordinates $y_i(0)=X_i(0)-\bar X(0)$ \eqref{eq:shape}, we rescaled along the principal directions of $Q(0)$ to preserve $R_0=1$ and give equal mean-square extents, $\lambda_1=\lambda_2=\lambda_3=2/(3N)$:
\begin{equation}\label{eq:isotropic-initial}
 y_i(0)\longmapsto\sqrt{\frac{2}{3N}}Q(0)^{-1/2}y_i(0),
 \qquad Q(0)\longmapsto\frac{2}{3N}\,\mathrm{Id}.
\end{equation}
This gives $R_0=1$ and $\mathcal A_0=0$. For this initial configuration the increase in mean anisotropy at the end of observation from $\kappa=0$ to
$5.2$ is $0.02504$, with interval $[0.01997,0.03012]$.
In Section~\ref{sec:balance}, the contributions to anisotropy are examined
using both initial geometries, $N=6$ and $50$, and couplings
$\kappa=0,5.2,5.6,6$ and $0,5.2,6-2/49,6$, respectively. The
$N=6$ settings have $M=1024$, while $N=50$ has $M=256$; the
initial $N=6$ configuration has $\mathcal A_0=0.2043$.

\section{Brownian motion, attraction, and the evolution of shape}
\label{sec:balance}

We study the origin of the increase in anisotropy
observed in Sec.~\ref{sec:geometry} and the dependence
of the resulting mean shape on the initial configuration.
We first separate the Brownian and interaction
contributions at the same physical time, and then compare
the observed shape evolution with Brownian and
equilibrium predictions.

\subsection{A balance for mean anisotropy}\label{sec:anisotropy-balance}

The attraction \eqref{eq:particles} acts along particle
separations. Their directions relative to the cloud's principal axes
are described by the mean pair-direction tensor
\begin{equation}\label{eq:pair-directions}
 C=\frac{2}{N(N-1)}\sum_{i<j}
 \frac{(y_i-y_j)(y_i-y_j)^{\mathsf T}}{|y_i-y_j|^2},
 \qquad \operatorname{tr}C=1.
\end{equation}
Here $y_i$ are the centered coordinates \eqref{eq:shape}.
An eigenvector of $C$ with a large eigenvalue indicates a direction
along which many pairs are aligned. The normalized gyration tensor
$\widehat Q$ \eqref{eq:eigenfractions} describes the relative extents
along the cloud's principal axes.

Symmetrizing the pair drift \eqref{eq:particles} and applying
It\^o's formula to $Q$ \eqref{eq:shape} gives
\begin{equation}\label{eq:tensor-virial}
 dQ=\frac{N-1}{N}(2\Id-\kappa C)\,dt+dM_Q,
\end{equation}
where $M_Q$ is a symmetric matrix of continuous local martingales.
The factor $N-1$ accounts for subtraction of the center of mass.
Equation~\eqref{eq:tensor-virial} is the centered stochastic form of
the tensor virial identity. Chavanis and Mannella~\cite{CM},
Appendix~I, Eq.~(302), give the corresponding identity for the
uncentered second moment, including logarithmic interactions in
arbitrary dimension. The covariance terms required to pass from
$Q$ to the relative anisotropy $\mathcal A$ \eqref{eq:anisotropy}
are derived in Appendix~\ref{app:anisotropy-balance}.

The mean relative anisotropy for a uniformly distributed centered configuration
of fixed spread is obtained from the normalized Gaussian equilibrium
described by Kendall~\cite[Sec.~4.2]{Kendall1990}:
\begin{equation}\label{eq:brownian-anisotropy}
 \mathcal A_*=\frac{d+2}{d(N-1)+2}.
\end{equation}
\begin{widetext}
Let $\tau$ be the whole-cloud observation time
\eqref{eq:shape-observation}. For the logarithmic pair attraction \eqref{eq:particles} under
condition \eqref{eq:collision-range}, the stopped mean satisfies,
for almost every $t\ge0$,
\begin{equation}\label{eq:anisotropy-balance}
\begin{aligned}
 \frac{d}{dt}\E[\mathcal A(\min\{t,\tau\})]
 ={}&\underbrace{-2[d(N-1)+2]\,
 \E\!\left[\mathbf1_{\{t<\tau\}}
 \frac{\mathcal A-\mathcal A_*}{R}\right]}_{\text{Brownian contribution}}\\
 &+\underbrace{\frac{d\kappa(N-1)}{d-1}\,
 \E\!\left[\mathbf1_{\{t<\tau\}}
 \frac{\operatorname{tr}(\widehat Q^2)-\operatorname{tr}(C\widehat Q)}{R}
 \right]}_{\text{interaction contribution}}.
\end{aligned}
\end{equation}
\end{widetext}
Here $\E$ denotes expectation over Brownian paths from the prescribed initial positions. The integrands are evaluated at time $t$ while $t<\tau$ and are
zero afterward. The stopping and integrability
arguments are given in Appendix~\ref{app:anisotropy-balance}.

The Brownian part of the pathwise drift has the sign of $\mathcal A_*-\mathcal A$
and tends to restore the value \eqref{eq:brownian-anisotropy}.
This value is positive because a finite collection of particles has
fluctuating principal extents. For an initially isotropic tensor,
$\widehat Q(0)=\Id/d$, the interaction contribution vanishes and the
initial Brownian rate is $2(d+2)/R(0)$, equal to $10$ for $d=3$
and $R(0)=1$. The interaction contribution depends on pair
directions as well as on anisotropy, through
$\operatorname{tr}(C\widehat Q)$.
For example, if $C=\Id/d$, its value is
$\kappa(N-1)\mathcal A/R\ge0$. The interaction term in
Eq.~\eqref{eq:tensor-virial} then decreases all principal variances at
the same absolute rate. The relative decrease
is larger for the smaller variances, so the normalized configuration
becomes more anisotropic.

For the modified drift kernel $K_\varepsilon$ \eqref{eq:kernel},
the weighted pair-direction tensor is
\begin{equation}\label{eq:modified-pair-directions}
 C_\varepsilon=\frac{2}{N(N-1)}\sum_{i<j}
 \frac{(y_i-y_j)(y_i-y_j)^{\mathsf T}}
 {\max(|y_i-y_j|^2,\varepsilon^2)}.
\end{equation}
Pairs separated by less than $\varepsilon$ have reduced weight,
and $\operatorname{tr}C_\varepsilon\le1$.
The Brownian and interaction contributions to the drift of
$\mathcal A$ are then
\begin{equation}\label{eq:anisotropy-rates}
\begin{aligned}
 B&=-\frac{2[d(N-1)+2]}{R}(\mathcal A-\mathcal A_*),\\
 I&=\frac{d\kappa(N-1)}{(d-1)R}
 \left[\operatorname{tr}C_\varepsilon\,
 \operatorname{tr}(\widehat Q^2)
 -\operatorname{tr}(C_\varepsilon\widehat Q)\right].
\end{aligned}
\end{equation}
All quantities are evaluated along the modified-drift trajectories.
The factor $\operatorname{tr}C_\varepsilon$ results from the
normalization by $\operatorname{tr}Q$; it equals one when every
pair separation exceeds $\varepsilon$.

For a single trajectory, let $M_{\mathcal A}(t)$ denote the stochastic integral of the Brownian increments in the change of anisotropy. With the Brownian and interaction drift rates $B$ and $I$ \eqref{eq:anisotropy-rates}, we have
\begin{equation}\label{eq:anisotropy-pathwise}
 d\mathcal A=(B+I)\,dt+dM_{\mathcal A},\qquad M_{\mathcal A}(0)=0.
\end{equation}
We integrate the two drift rates over the observed part of each trajectory and take the expectation $\E$ over Brownian paths from the prescribed initial configuration:
\begin{equation}\label{eq:integrated-shape}
\begin{gathered}
 J_B(t)=\int_0^{\min\{t,\tau\}}B(v)\,dv,\quad
 J_I(t)=\int_0^{\min\{t,\tau\}}I(v)\,dv,\\
 \E[\mathcal A(\min\{t,\tau\})-\mathcal A_0]
 =\E[J_B(t)+J_I(t)].
\end{gathered}
\end{equation}
For every fixed $\varepsilon>0$, the positive lower level $a$ and
finite observation time $T$ make the stopped martingale square
integrable. This justifies the expectation identity independently of
any collision of a smaller group; see
Appendix~\ref{app:anisotropy-balance}.

\begin{figure*}[htbp]\centering
\includegraphics[width=.94\textwidth]{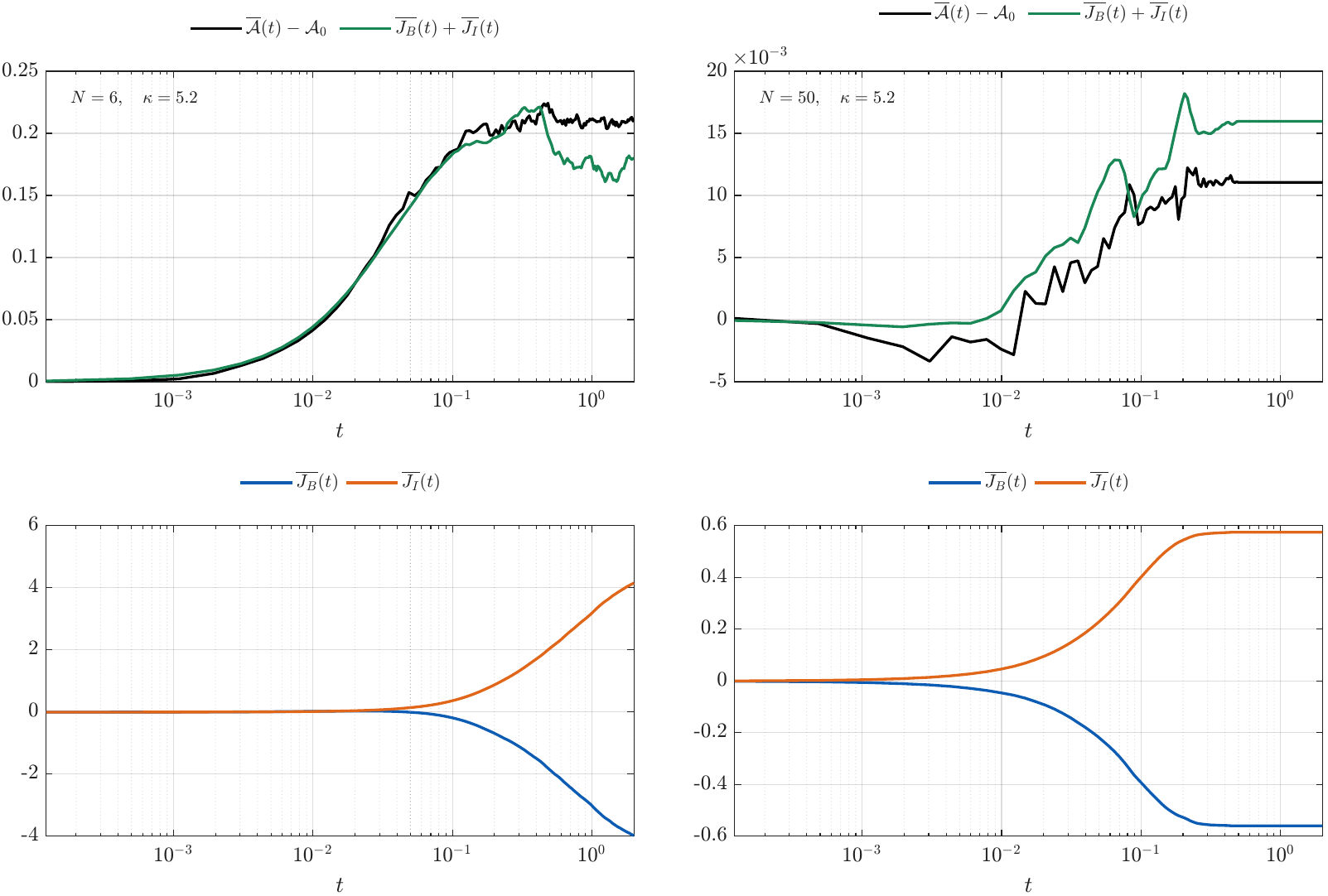}
\caption{Anisotropy balance \eqref{eq:integrated-shape} at
$\kappa=5.2$, for $N=6$ (left) and $N=50$ (right).
Top: mean change $\overline{\mathcal A}(t)-\mathcal A_0$ and sum of the mean Brownian and interaction contributions, $\overline J_B(t)+\overline J_I(t)$. Bottom: $\overline J_B(t)$ and $\overline J_I(t)$ separately. The vertical dotted line at $t=0.05$ marks the interpolation comparison described in the text.}
\label{fig:anisotropy-balance}
\end{figure*}

The integrals \eqref{eq:integrated-shape} are accumulated
at every accepted integration step, up to the numerical stopping
time specified by the detection conditions \eqref{eq:detector}. In
Figure~\ref{fig:anisotropy-balance}, their sum is compared with the
mean anisotropy increase at common physical times for the original
configurations with $\kappa=5.2$. The separate integrals have
opposite signs and are much larger than their sum. For $N=6$,
the Brownian and interaction contributions have terminal means $\overline J_B=-3.978$ and $\overline J_I=4.158$, while the measured
mean anisotropy increase is $0.210$. The corresponding values for
$N=50$ are $-0.559$, $0.575$, and $0.011$. The observed increase
is accompanied by an interaction contribution whose integrated mean
exceeds the magnitude of the Brownian contribution.

For the curves in Figure~\ref{fig:anisotropy-balance}, we estimated the mean anisotropy $\overline{\mathcal A}(t)$ at specified physical times. Between recorded times we interpolated each path's anisotropy linearly before averaging. For the original six-particle configuration, using the first recorded value at or after $t$ instead changed the mean by at most $0.00249$ across the tested times and couplings, and by at most $0.00111$ for $t\ge0.05$. The vertical dotted line in the two left panels marks $t=0.05$.

Sampling uncertainty for the balance is calculated from the pathwise difference
$\mathcal A(\min\{t,\tau\})-\mathcal A_0-J_B(t)-J_I(t)$.
Fifteen of the sixteen baseline endpoint comparisons have pointwise
$95\%$ intervals containing zero. For the initially isotropic
$N=50$, $\kappa=5.2$ configuration, the mean difference is $-0.0252$,
with interval $[-0.0461,-0.0043]$. The pathwise identity
\eqref{eq:anisotropy-pathwise} includes a stochastic integral whose sample mean can contribute to the residual $\Delta\mathcal A-J_B-J_I$.

To assess the mean balance \eqref{eq:integrated-shape}, we calculated
$M=1024$ independent trajectories from the isotropic initial
configuration \eqref{eq:isotropic-initial}, with
\begin{equation}\label{eq:independent-balance-settings}
\begin{gathered}
 N=50,\quad d=3,\quad \kappa=5.2,\quad \ell=2,\\
 R_0=1,\quad a=0.05,\quad b=4,\quad T=2,\\
 \varepsilon=0.00319438\ldots.
\end{gathered}
\end{equation}
All $1024$ trajectories satisfy the upper-level detection condition
\eqref{eq:detector}; the test therefore concerns shape evolution
during expansion. The stochastic
integral in Eq.~\eqref{eq:anisotropy-pathwise} was accumulated
directly using the Brownian increments of each accepted numerical
step and the gradient of $\mathcal A$ at its starting configuration.
Let $\tau_m$ be the recorded numerical stopping time and $J_{M,m}$
the resulting approximation to $M_{\mathcal A}(\tau_m)$. The
integrals $J_{B,m},J_{I,m}$ use trapezoidal quadrature up to the
same endpoint. The anisotropy increase and numerical discrepancy are
\begin{equation}\label{eq:balance-verification-error}
\begin{aligned}
 \Delta\mathcal A_m&=\mathcal A_m(\tau_m)-\mathcal A_m(0),\\
 e_m&=\Delta\mathcal A_m-J_{B,m}-J_{I,m}-J_{M,m}.
\end{aligned}
\end{equation}
The prescribed primary comparison is the sample mean of
$\Delta\mathcal A-J_B-J_I$. Its $95\%$ Student interval contains
zero (Table~\ref{tab:balance-verification}). After subtracting the recorded stochastic integral $J_{M,m}$ for each trajectory, we obtain a mean residual
$\overline e=2.11\times10^{-5}$. The intervals describe sampling
uncertainty in the numerical estimates.
\begin{table}[htbp]\centering
\caption{Mean terminal change in anisotropy, its integrated contributions and residual $e_m$ \eqref{eq:balance-verification-error}, for $M=1024$ paths at the parameters \eqref{eq:independent-balance-settings}. Intervals are pointwise $95\%$ confidence intervals for the means.}
\label{tab:balance-verification}
\begin{tabular}{lrr}
\toprule
Quantity & Mean & Interval\\
\midrule
$\Delta\mathcal A$ & $0.05804$ & $[0.05576,0.06032]$\\
$\Delta\mathcal A-J_B-J_I$ & $-0.00904$ & $[-0.01987,0.00179]$\\
$J_M$ & $-0.00906$ & $[-0.01988,0.00176]$\\
$e$ & $0.0000211$ & $[-0.000235,0.000277]$\\
\bottomrule
\end{tabular}
\end{table}

\begin{figure*}[htbp]\centering
\includegraphics[width=.94\textwidth]{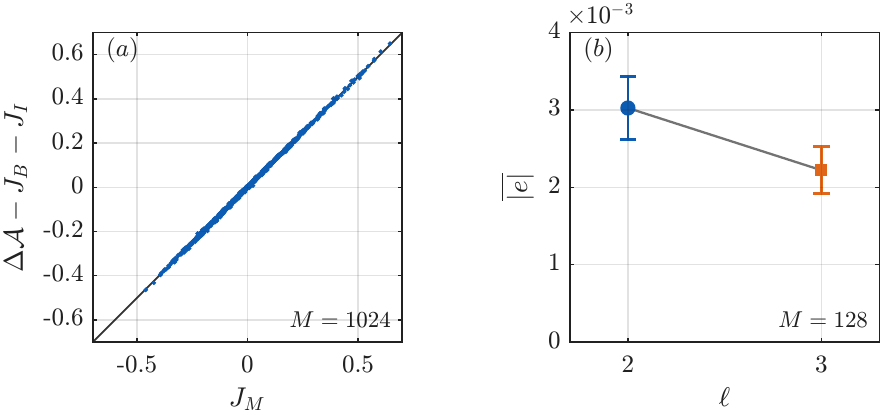}
\caption{Independent balance test \eqref{eq:independent-balance-settings}.
(a) Endpoint difference $\Delta\mathcal A-J_B-J_I$ and stochastic
integral $J_M$, $M=1024$, $\ell=2$; line: equality.
(b) Mean absolute discrepancy $\overline{|e|}$
\eqref{eq:mean-absolute-balance-error} for the same $128$ paths at refinement levels $\ell=2,3$;
bars: pointwise $95\%$ Student intervals.}
\label{fig:balance-verification}
\end{figure*}

In Figure~\ref{fig:balance-verification}(a), the difference
$\Delta\mathcal A-J_B-J_I$ is compared with $J_M$ for each
trajectory. The points lie close to the line $\Delta\mathcal A-J_B-J_I=J_M$. Numerical sensitivity
was assessed by repeating the first $128$ trajectories with the same
Brownian realizations at $\ell=3$. For these matched trajectories,
the mean absolute discrepancy is
\begin{equation}\label{eq:mean-absolute-balance-error}
 \overline{|e|}=\frac1{128}\sum_{m=1}^{128}|e_m|.
\end{equation}
It decreases from
$0.003026$ to $0.002222$ [Figure~\ref{fig:balance-verification}(b)].
The paired change has $95\%$ interval $[-0.001208,-0.000399]$.
The corresponding change in mean anisotropy increase is
$-4.72\times10^{-5}$, with interval $[-0.000613,0.000518]$.
In the independent sample, the stochastic integral $J_M$ accounted for part of the measured change along individual paths [Figure~\ref{fig:balance-verification}(a)]. For the original $N=50$, $\kappa=5.2$ sample with isotropic initial shape, we did not record $J_M$, so its contribution to the mean residual $-0.0252$ is unknown.

\subsection{A Brownian reference for shape relaxation}

The inverse spread \eqref{eq:anisotropy-rates} suggests
expressing the evolution in terms of the rescaled time
\begin{equation}\label{eq:rescaled-time}
\begin{aligned}
 s(t)&=\int_0^t\frac{dv}{2R(v)},&
 u_i&=\frac{y_i}{\sqrt{2R}},\\
 \sum_i u_i&=0,& \sum_i|u_i|^2&=1.
\end{aligned}
\end{equation}
The variables \eqref{eq:rescaled-time} are defined while
$R>0$; the observed path extends to $s(\tau)$.
For a contracting cloud, more rescaled time elapses per unit
physical time. For the singular interaction, the normalized
configuration $u=(u_1,\ldots,u_N)$ evolves autonomously in $s$.
At $\kappa=0$, Kendall's Brownian shape diffusion
\cite[Eqs.~(2.8)]{Kendall1990}, together with independence from
the radial motion, gives the exact prediction
\begin{equation}\label{eq:brownian-shape}
 \E[\mathcal A(s)\mid s(\tau)\ge s]
 =\mathcal A_*+(\mathcal A_0-\mathcal A_*)
 e^{-4[d(N-1)+2]s}.
\end{equation}
At rescaled time $s$ we average only over trajectories for which $s(\tau)\ge s$. For independent Brownian particles started from fixed positions, the normalized configuration $u(s)$ \eqref{eq:rescaled-time} is independent of the spread history that determines $s(\tau)$. Its distribution in this group is therefore the same as in the full ensemble (Appendix~\ref{app:angular-equilibrium}).
\begin{figure*}[htbp]\centering
\includegraphics[width=.94\textwidth]{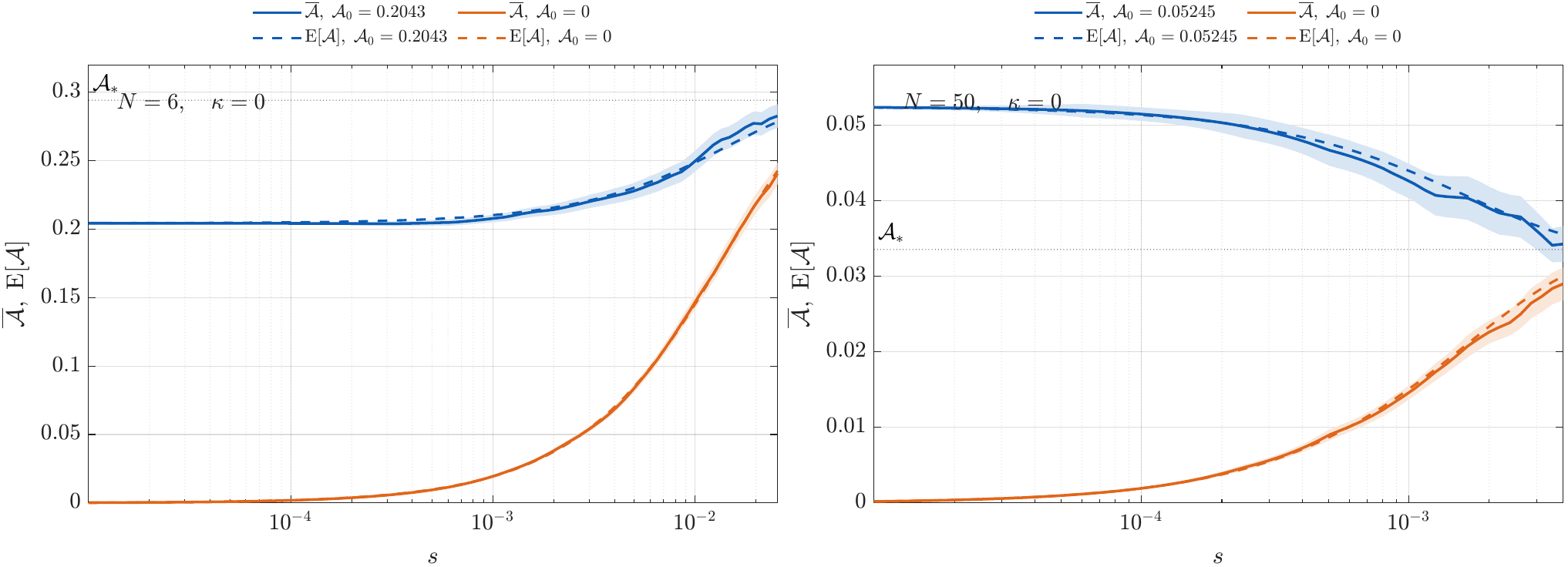}
\caption{Mean anisotropy for independent Brownian particles,
$\kappa=0$, $d=3$. Solid curves: mean relative anisotropy for the original and isotropic starting configurations. Dashed curves: Eq.~\eqref{eq:brownian-shape}.
The horizontal dotted line is $\mathcal A_*$.}
\label{fig:brownian-limit}
\end{figure*}

In Figure~\ref{fig:brownian-limit} we compare the simulated mean anisotropy at $\kappa=0$ with the Brownian prediction \eqref{eq:brownian-shape}. At each displayed
value of $s$, at least $90\%$ of each initial group remains under
observation. For each starting configuration, the measured mean anisotropy approaches the Brownian value $\mathcal A_*$ \eqref{eq:brownian-anisotropy}, which depends on $N$. Some early $N=6$ values
differ from Eq.~\eqref{eq:brownian-shape} beyond their pointwise
sampling intervals. Here $s$ is calculated by numerical integration of $1/(2R)$ \eqref{eq:rescaled-time}; between saved observations we interpolate the simulated anisotropy.
The finite observation time can leave a residual initial-shape
dependence: for $N=6$ with
an isotropic start, the terminal mean is $0.2679$, compared with
$\mathcal A_*=0.2941$. Averaging Eq.~\eqref{eq:brownian-shape} over
the terminal rescaled times gives $0.2753$, compatible within the
estimated sampling uncertainty.

\subsection{Equilibrium of the normalized configuration}
\label{sec:angular-equilibrium}

For planar Keller--Segel particles, Fournier and Tardy construct
a diffusion of the normalized configuration with a Gibbs density
\cite[Eq.~(8), Proposition~6(ii)]{FT}. After a change of time, the radial motion and the dynamics of the normalized positions can be represented by independent processes
\cite[Proposition~10]{FT}. For the normalized configuration of particles moving in the plane, Tardy proves uniform exponential convergence in total variation under the hypotheses of Proposition~40 in Ref.~\cite{Tardy2026}. We use the radial and angular construction in three
dimensions. For the singular interaction \eqref{eq:particles},
the logarithmic pair potential gives the density
\begin{equation}\label{eq:angular-equilibrium}
 \pi_\kappa(u)=\frac1{Z_\kappa}
 \prod_{i<j}|u_i-u_j|^{-\kappa/N}
\end{equation}
on the centered unit sphere \eqref{eq:rescaled-time}.
Here $Z_\kappa$ is the integral of the product with respect to
sphere surface measure $d\sigma$. For $d=3$, $N\ge3$, and
$\kappa\ge0$, its exact integrability condition is
\begin{equation}\label{eq:angular-integrability}
 Z_\kappa<\infty
 \quad\Longleftrightarrow\quad
 \kappa<\frac{6N}{N-1}.
\end{equation}

Assume, in addition, the collision-free parameter condition
\eqref{eq:collision-range} and pairwise-distinct initial positions.
Then the normalized configuration $u(s)$ is defined for every
$s\ge0$. The density \eqref{eq:angular-equilibrium} is its unique
invariant probability density, and the distribution of $u(s)$ converges to $\pi_\kappa$ in total variation from every fixed initial configuration $u(0)=u_0$. Thus the largest difference between the two probabilities assigned to a shape event tends to zero as $s\to\infty$. Writing $\E_{u_0}$ for expectation from this initial configuration, we obtain
\begin{equation}\label{eq:angular-mean-limit}
 \lim_{s\to\infty}\E_{u_0}\mathcal A(u(s))
 =\int\mathcal A(u)\pi_\kappa(u)\,d\sigma(u).
\end{equation}
Thus the limiting distribution of relative particle positions,
and the resulting mean anisotropy, are independent of the initial
shape. The proof is in Appendix~\ref{app:angular-equilibrium}.

For the logarithmic pair attraction \eqref{eq:particles}, both drift contributions in \eqref{eq:anisotropy-balance} are proportional to $1/R$. In rescaled time \eqref{eq:rescaled-time}, the factor $dt/ds=2R$ cancels this dependence. At equilibrium the mean anisotropy is constant, so the Brownian and interaction contributions averaged over $\pi_\kappa$ \eqref{eq:angular-equilibrium} sum to zero. Hence
\begin{equation}\label{eq:equilibrium-shape-balance}
\begin{aligned}
 \E_{\pi_\kappa}\mathcal A
 ={}&\mathcal A_*+\frac{d\kappa(N-1)}
 {2(d-1)[d(N-1)+2]}\\
 &\times\E_{\pi_\kappa}\!\left[
 \operatorname{tr}(\widehat Q^2)-\operatorname{tr}(C\widehat Q)
 \right].
\end{aligned}
\end{equation}
For $N=6$, we calculate the equilibrium mean
$\E_{\pi_\kappa}\mathcal A$ directly from the density
\eqref{eq:angular-equilibrium}. The integral is reduced analytically
before numerical quadrature; the reduction and independent checks
are given in Appendix~\ref{app:direct-integration}. At each of
$\kappa=5.6,6$, $16$ independently randomized quadrature rules use
$2^{18}$ points each. The uncertainty is estimated between these
independent calculations. The results are listed in
Table~\ref{tab:direct-equilibrium}.

\begin{table}[htbp]\centering
\caption{Direct integration of the equilibrium mean anisotropy
$\E_{\pi_\kappa}\mathcal A$ for the density
\eqref{eq:angular-equilibrium}, with $N=6$ and $d=3$.
The last column is the estimated half-width of the $95\%$ interval for the equilibrium mean.}
\label{tab:direct-equilibrium}
\begin{tabular}{ccc}
\toprule
$\kappa$ & $\E_{\pi_\kappa}\mathcal A$ & $95\%$ half-width\\
\midrule
$0$   & $0.294046$ & $0.000102$\\
$5.6$ & $0.446515$ & $0.000153$\\
$6$   & $0.480457$ & $0.000157$\\
\bottomrule
\end{tabular}
\end{table}

At $\kappa=0$, the result agrees with the exact Brownian mean
$\mathcal A_*=5/17$ \eqref{eq:brownian-anisotropy}.
At $\kappa=5.6$ and $6$, the equilibrium means exceed
$\mathcal A_*$. Equation~\eqref{eq:equilibrium-shape-balance}
then implies a positive stationary mean of its interaction term.
This gives a quantitative measure of the increased anisotropy
associated with attraction.

\begin{figure*}[htbp]\centering
\includegraphics[width=\textwidth]{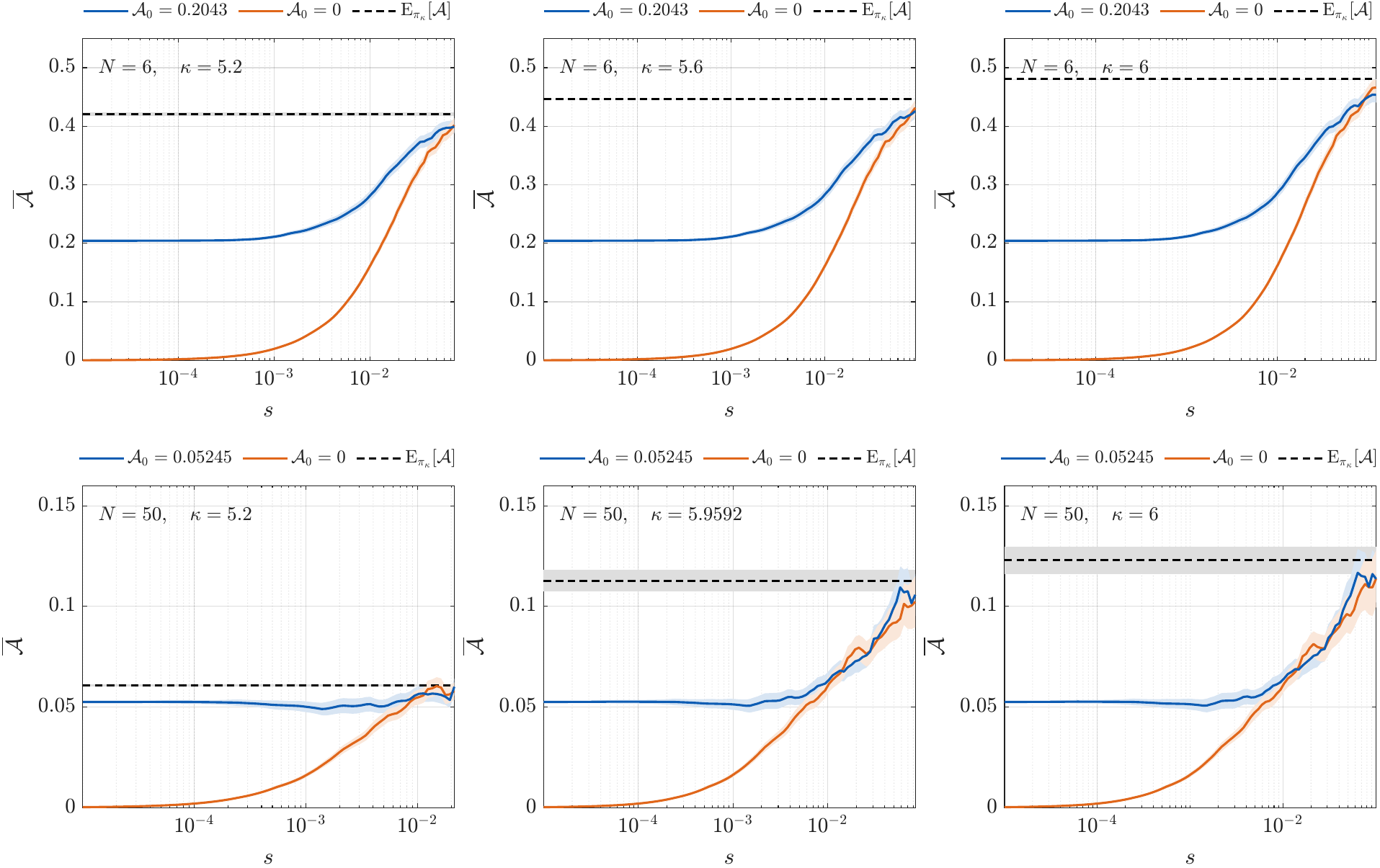}
\caption{Mean of the relative anisotropy $\mathcal A$ \eqref{eq:anisotropy} at
rescaled time $s$ \eqref{eq:rescaled-time}, conditional on reaching
$s$. Top: $N=6$; bottom: $N=50$.
Dashed lines: equilibrium means for the density
\eqref{eq:angular-equilibrium}; direct integration is used for
$N=6$, $\kappa=5.6,6$. Bands: pointwise $95\%$ uncertainty intervals.}
\label{fig:shape-relaxation}
\end{figure*}

In each panel of Figure~\ref{fig:shape-relaxation}, the dashed line marks the equilibrium mean relative anisotropy $\E_{\pi_\kappa}[\mathcal A]$ \eqref{eq:angular-mean-limit}. The curves are the simulated means of $\mathcal A$ at each rescaled time $s$ for the original and isotropic starting configurations. Within each panel we display only times $s$ reached before or at the end of observation by at least $90\%$ of the paths from each starting configuration.

For $N=6$ at $\kappa=5.6$ and $6$, we calculated the equilibrium mean by direct integration. In the other four panels we estimated it by sampling normalized configurations from $\pi_\kappa$ and averaging their anisotropies. In the Metropolis method, we propose random changes to the current configuration and accept or reject each change with probabilities chosen to sample $\pi_\kappa$. For each parameter setting we used four independent runs and included both correlations between successive values and variation among the four run means in the estimated uncertainty.

For $N=50$ and $\kappa=5.2$, all 256 trajectories from the original configuration reached $b=4$. Their mean anisotropy at first arrival was $0.06350$ (Figure~\ref{fig:expanding-shape}), close to the equilibrium estimate $0.06070$ (Figure~\ref{fig:shape-relaxation}).

The terminal means refer to the observation time $\tau$
\eqref{eq:shape-observation}, which varies between trajectories.
For $N=6$, $\kappa=6$, they are $0.4676$ and $0.4608$ for the
original and isotropic initial configurations, respectively,
compared with the equilibrium mean $0.48046$.
The pointwise $95\%$ intervals for the terminal mean minus the
equilibrium mean are $[-0.02674,0.00095]$ and
$[-0.03325,-0.00597]$, respectively. For the isotropic start, the difference gives $p=0.0049$ when tested individually. We tested two particle numbers, four couplings per particle number and two initial shapes. With Holm's adjustment to control the probability of a false declaration of a difference across these sixteen tests, $p=0.073$. For both starting configurations at $N=6$, $\kappa=6$, the simulated means in Figure~\ref{fig:shape-relaxation} remain below $\E_{\pi_\kappa}\mathcal A$ over the displayed range of $s$.
For logarithmic pair attraction \eqref{eq:particles} under condition \eqref{eq:collision-range}, suppose the initial positions are fixed. Whether observation extends to a specified rescaled time $s$ depends only on the spread history. The normalized configuration $u(s)$ is independent of that history, so whenever $\Prob(s(\tau)\ge s)>0$,
\begin{equation}\label{eq:angular-observation-law}
 \operatorname{Law}(u(s)\mid s(\tau)\ge s)
 =\operatorname{Law}(u(s)).
\end{equation}
Here $\operatorname{Law}(u(s))$ denotes the distribution of normalized particle positions at $s$, and the expression on the left is the distribution among trajectories still observed at $s$.

In the simulations, we use $K_\varepsilon$ \eqref{eq:kernel}. Its modification radius in normalized coordinates, $\varepsilon/\sqrt{2R}$, varies with the spread. A difference between the simulated mean in Figure~\ref{fig:shape-relaxation} and the equilibrium mean for logarithmic attraction can therefore reflect both finite observation time and the modification of the drift.

\subsection{Mean shape at a common rescaled time}\label{sec:direct-shape}

We next study whether the mean anisotropy approaches the same value from two different initial shapes.
In Figure~\ref{fig:shape-relaxation} the radial
observation ends at $\tau$ \eqref{eq:shape-observation}, so the
number of trajectories decreases as $s$ increases. We now evolve
the relative coordinates $u_i$ \eqref{eq:rescaled-time} directly
on the centered unit sphere. All $M=2048$ trajectories for each
initial shape and attraction reach $s=2$. The original configuration
has $\mathcal A_0=0.2043$. Applying the transformation
\eqref{eq:isotropic-initial} gives the second configuration, with
$\mathcal A_0=0$.

To treat close pairs at a fixed fraction of the cloud size, we use
the kernel $K_\eta$ \eqref{eq:kernel} at separation $u_i-u_j$,
with radius $\eta=0.005$ in the normalized coordinates. In the
particle coordinates this radius would be $\eta\sqrt{2R}$. In this calculation we project the Brownian increments and the pair drift onto the
tangent space of the sphere. For six particles in three dimensions,
the Euler step also includes the inward It\^o drift $-14u$ for Brownian
motion on the sphere, and the coordinates are normalized to unit
length after each step. For relative separation $r=|u_i-u_j|$, the modified pair potential
and the corresponding equilibrium density on the centered unit sphere are
\begin{equation}\label{eq:relative-potential}
\begin{aligned}
 \phi_\eta(r)&=
 \begin{cases}
 \log\eta+\tfrac12[(r/\eta)^2-1], & 0\le r<\eta,\\
 \log r, & r\ge\eta ,
 \end{cases}\\
 \pi_{\kappa,\eta}(u)&=\frac{1}{Z_{\kappa,\eta}}
 \exp\!\left[-\frac{\kappa}{N}\sum_{i<j}\phi_\eta(|u_i-u_j|)\right].
\end{aligned}
\end{equation}

The factor $Z_{\kappa,\eta}$ normalizes the density with respect to surface measure. The equilibrium mean $\E_{\pi_{\kappa,\eta}}\mathcal A$ for this radius, obtained by integration as described in
Appendix~\ref{app:direct-integration}, is $0.44646$ at $\kappa=5.6$
and $0.48023$ at $\kappa=6$. Both are close to the singular-model
values in Table~\ref{tab:direct-equilibrium}.

\begin{figure*}[htbp]\centering
\includegraphics[width=\textwidth]{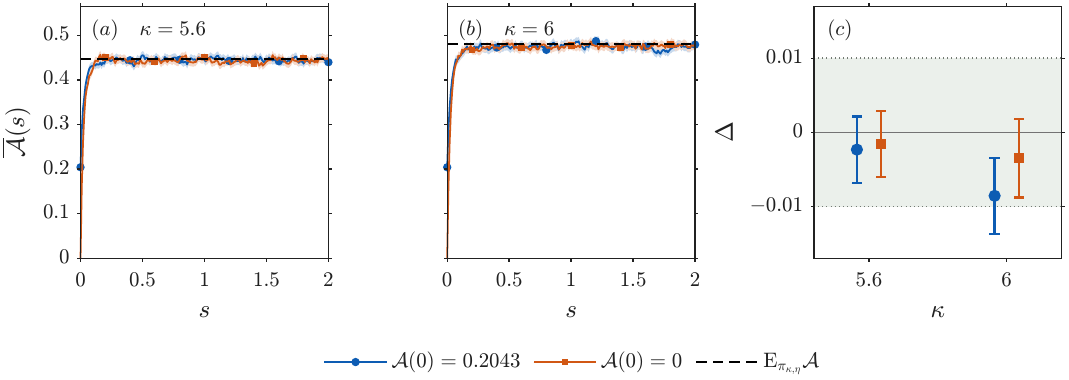}
\caption{Mean relative anisotropy for $N=6$ and $d=3$.
(a,b) Mean anisotropy for the original and isotropic starting configurations, with pointwise
$95\%$ intervals and the equilibrium mean at $\eta=0.005$ (dashed).
(c) Simulated mean on $1.5\le s\le2$ minus the equilibrium mean, $\Delta$ \eqref{eq:shape-window},
with simultaneous $95\%$ intervals. Shading marks $|\Delta|\le0.01$.}
\label{fig:direct-shape}
\end{figure*}

In Figure~\ref{fig:direct-shape}(a,b), the sample mean anisotropy is
plotted against rescaled time $s$. We compare the mean over a time
interval $[s_1,s_2]$ with the equilibrium mean at the same radius.
The time average and the difference from equilibrium are
\begin{equation}\label{eq:shape-window}
\begin{aligned}
 \overline{\mathcal A}_{[s_1,s_2]} &=
 \frac{1}{M(s_2-s_1)}\sum_{m=1}^M
       \int_{s_1}^{s_2}\mathcal A_m(s)\,ds,\\
 \Delta &=\overline{\mathcal A}_{[s_1,s_2]}
             -\E_{\pi_{\kappa,\eta}}\mathcal A .
\end{aligned}
\end{equation}
Here the expectation is taken with respect to the density $\pi_{\kappa,\eta}$ \eqref{eq:relative-potential}.
We use adjacent intervals $[0.5,0.75]$, $[0.75,1]$ and, separately,
$[1,1.5]$, $[1.5,2]$. For each pair, simultaneous $95\%$ intervals
cover four differences between the mean over the later interval and its equilibrium value, four changes between
intervals and two differences between initial shapes. Bonferroni-adjusted
Student intervals use independent trajectories, pair the two time
averages on each path, and include the integration uncertainty in
the equilibrium means. Agreement to $0.01$ requires the entire
interval for a difference to lie in $[-0.01,0.01]$.

At $\kappa=5.6$, the means over $1.5\le s\le2$ are $0.4441$
and $0.4449$, respectively, for the original and isotropic
configurations. Each agrees with the equilibrium mean $0.44646$
to within $0.01$, and the difference between the two initial
groups meets the same criterion. The change from $[1,1.5]$ to
$[1.5,2]$ for the isotropic start has interval $[-0.0016,0.0109]$,
so a change slightly larger than $0.01$ is still compatible with
these data. At $\kappa=6$, the corresponding
means are $0.4717$ and $0.4768$. The isotropic group agrees with
$0.48023$ to within $0.01$. For the original configuration the
mean is lower by $0.0086$. The simultaneous interval for
$\Delta$ is $[-0.0137,-0.0034]$, which establishes the sign of
the difference while allowing a deficit greater than $0.01$.

Separate ensembles of $1024$ trajectories per initial shape and
coupling were used to halve either the radius $\eta$ or every
time-step bound. The intervals for these differences are simultaneous
over sixteen comparisons. At $\kappa=5.6$, all four changes in the
mean over $1.5\le s\le2$ lie within the tolerance, including their simultaneous
$95\%$ intervals. At $\kappa=6$ the intervals extend beyond the
tolerance. In particular, halving the step bounds increases the
original-configuration mean by $0.0076$, with interval
$[-0.0017,0.0169]$. The observations therefore allow both
finite-time relaxation and time discretization to contribute to the
measured deficit. For independent Brownian motion, the simulated means from both starting configurations agree with the time-dependent mean \eqref{eq:brownian-shape} to the
prescribed Brownian tolerance of $0.02$ at all six test times,
with simultaneous intervals for the twelve comparisons.

\section{Discussion and conclusions}\label{sec:conclusions}

Attraction changes both the size of a particle cloud and the relative
distribution of particles within it. The simulations show increasing
mean anisotropy relative to its initial value among clouds that
reach half their initial spread.
They also show greater anisotropy under attraction than in matched
simulations with $\kappa=0$, in ensembles whose trajectories all
reach the outer observation level. These
comparisons distinguish the evolution of shape from overall
contraction. A cloud can become more unequal in its principal extents
while its spread increases.

The anisotropy balance \eqref{eq:anisotropy-balance} explains how
these changes arise from Brownian motion and pair attraction. The Brownian
contribution is directed toward the finite-particle reference value
$\mathcal A_*$ \eqref{eq:brownian-anisotropy}. For the singular interaction, longer pair separations contribute
more to the cloud's squared extent, whereas every pair has equal
weight in the attractive contribution to its second-moment tensor.
The interaction contribution to anisotropy is positive when longer
separations preferentially align with the cloud's more extended
principal directions. Its sign therefore depends on the configuration. In the
common-time comparisons of Figure~\ref{fig:anisotropy-balance}, the
positive mean interaction contribution exceeds the opposing Brownian
contribution. Direct recording of the
stochastic integral and matched time-step refinement support this
interpretation at the independently tested parameters.

The separation of size and relative configuration also gives an
equilibrium interpretation. Extending the planar construction
\cite{FT,Tardy2026}, we establish the equilibrium density
\eqref{eq:angular-equilibrium} and convergence to it in three
dimensions under condition \eqref{eq:collision-range}. For fixed $N$ and $\kappa$ in this range, all pairwise-distinct initial arrangements approach the same distribution of normalized positions as $s\to\infty$. The limiting mean anisotropy \eqref{eq:angular-mean-limit} is consequently independent of the initial shape, even while the physical size of the cloud changes. Rotational symmetry permits
anisotropic individual configurations with no preferred direction
in the equilibrium ensemble. Direct integration gives independent
reference means for the six-particle equilibrium density, with
estimated uncertainty in Table~\ref{tab:direct-equilibrium}.
Following every relative configuration to the same rescaled time
gives a direct test of how much of the initial shape persists.
At $\kappa=5.6$ the mean anisotropies over $1.5\le s\le2$ from the original and isotropic configurations agree with each other and with the equilibrium prediction to
within $0.01$ (Figure~\ref{fig:direct-shape}). Stronger attraction
increases the mean over this interval for both starting shapes. At $\kappa=6$ the mean over this interval from the original configuration lies below its equilibrium value. These finite-time conclusions concern the
mean of the relative anisotropy $\mathcal A$ \eqref{eq:anisotropy}.

For a designated subset, the surrounding particles provide an
additional geometric influence. Keeping the subset's initial
coordinates fixed while moving the other particles farther away
gives a lower estimated contraction fraction
$\widehat F_{a,S}(T)$ \eqref{eq:incidence} at all tested settings,
with pointwise $95\%$ intervals for the decrease excluding zero
in four of the six settings. The
initial outside contribution $D_S^{\rm out}(X(0))$
\eqref{eq:outside-subset} is compressive and becomes weaker after
this displacement. The weaker initial compression is consistent with the lower contraction fractions in Figure~\ref{fig:subset-surroundings}(c,d). The conditional contraction-time distribution
$G_{a,S}$ \eqref{eq:conditional} describes trajectories that reach
the lower spread level before the upper level and by the observation
time $T$. The response of $G_{a,S}$ can differ from that of the contraction
probability because changes in the surroundings also change which
trajectories contribute.

For the $50$-particle cloud near its contraction threshold, the
independent ensemble reproduces the increase in anisotropy at
half the initial spread. At the smaller observation level
$a=0.05$, its contraction fraction agrees with the radial
prediction within sampling uncertainty. Reaching $R_0/2$ and
reaching $a$ are distinct events. Recording particle coordinates
at $R_0/2$ allows us to compare shapes at a common size; counting first arrivals at $a$ allows us to estimate the contraction probability \eqref{eq:incidence}.

Together, the radial law \eqref{eq:radial}, the outside contribution
\eqref{eq:outside-subset}, and the anisotropy balance
\eqref{eq:anisotropy-balance} connect aggregation probabilities with
the evolving geometry. They allow particle arrangements with the
same size to be distinguished by their shape and surroundings,
providing a physical basis for studying how initial organization
affects subsequent aggregation.

\begin{acknowledgments}
The calculations used computing resources of the Digital Research
Alliance of Canada. A.S. acknowledges support from the Natural Sciences
and Engineering Research Council of Canada through Discovery Grant
RGPIN-2024-04308.

OpenAI Codex (Astra 6) and Anthropic Claude (Fable 5.2)
were used to assist with the
preparation and testing of the simulation, preliminary analysis, figure scripts, verification of selected identities and numerical results, and proofreading and text editing.
\end{acknowledgments}

\section*{Data availability}
No data were created or analyzed in this study.

\appendix
\section{Collision control in three dimensions}
\label{app:collision-control}

Assume \eqref{eq:collision-range}, pairwise-distinct initial
positions, and $0<a<R(0)<b<\infty$. Let $\zeta$ denote the endpoint of the maximal interval of existence of the local solution of Eq.~\eqref{eq:particles},
obtained by stopping when a pair distance reaches $1/m$ or a
particle 
distance to the origin reaches $m$, then increasing $m$. Set
$\tau=\min\{\tau_a,\tau_b,T\}$, with $T<\infty$.
The following argument is an adaptation of the decreasing-group
localization in Ref.~\cite[Lemma~15, Step~3]{FJ}; see also
Ref.~\cite[Lemma~18]{FT}.

First, $\delta_k$ \eqref{eq:proper-dimensions} is a concave
function of $k$ for $\kappa\ge0$. Its minimum over
$2\le k\le N-1$ occurs at an endpoint. The inequalities
$\delta_2\ge2$ and $\delta_{N-1}\ge2$ are precisely
\eqref{eq:collision-range}.

For a group $S$ of $k$ particles, It\^o's formula applied to
its spread \eqref{eq:spread} gives, before $\zeta$,
\begin{equation}\label{eq:subset-spread-proof}
 dR_S=(\delta_k+D_S^{\rm out})\,dt+2\sqrt{R_S}\,dB_S,
\end{equation}
where $D_S^{\rm out}$ \eqref{eq:outside-subset} is the
contribution from particles outside $S$, and $B_S$ is a
one-dimensional Brownian motion. We prove by decreasing induction
in $k$ that every $k$-particle spread has positive infimum on
$[0,\min\{\zeta,\tau\})$. For the group of all $N$ particles, $R\ge a$.
Suppose the claim holds for all groups of $k+1$ particles,
and stop additionally when any such spread reaches $\eta>0$.
For $j\notin S$,
\begin{equation}\label{eq:enlarged-subset-proof}
 R_{S\cup\{j\}}=R_S+
 \frac{k}{2(k+1)}|X_j-\bar X_S|^2.
\end{equation}

If $R_S\le\eta/4$, every outside particle stays a positive
distance from every point of the line segments joining
$\bar X_S$ to the particles in $S$. With time dependence
omitted, define the external vector drift by
\[
g_S(x)=-\frac{\kappa}{N}\sum_{j\notin S}
\frac{x-X_j}{|x-X_j|^2}.
\]
The derivatives of $g_S$ are uniformly bounded along
these segments. The mean value theorem therefore gives
\[
|g_S(X_i)-g_S(\bar X_S)|
\le C_\eta |X_i-\bar X_S|,
\qquad i\in S.
\]
Since
\[
\sum_{i\in S}(X_i-\bar X_S)=0,
\]
the definition of $D_S^{\rm out}$ gives
\[
\begin{aligned}
D_S^{\rm out}
&=\sum_{i\in S}(X_i-\bar X_S)\cdot g_S(X_i)\\
&=\sum_{i\in S}(X_i-\bar X_S)\cdot
\bigl(g_S(X_i)-g_S(\bar X_S)\bigr).
\end{aligned}
\]
Hence
\[
|D_S^{\rm out}|
\le C_\eta\sum_{i\in S}|X_i-\bar X_S|^2
=2C_\eta R_S.
\]
After redenoting the constant $C_\eta$, we obtain
\begin{equation}\label{eq:outside-local-bound}
 |D_S^{\rm out}|\le C_\eta R_S.
\end{equation}
Therefore, the drift of $-\log R_S$ is
\begin{equation}\label{eq:log-subset-proof}
 \frac{2-\delta_k}{R_S}-\frac{D_S^{\rm out}}{R_S}
 \le C_\eta.
\end{equation}
As $R_S\downarrow0$, $-\log R_S\to+\infty$, while the
drift estimate \eqref{eq:log-subset-proof} applies only
for sufficiently small $R_S$.
We therefore replace it by a nonnegative smooth function that equals
$\log(1/r)$
plus a constant near zero and is constant for $r\ge\eta/4$.
Its transition region can be chosen where
\eqref{eq:outside-local-bound} holds. 
We first apply It\^o's formula up to $\zeta_m$.
The localization is removed below by letting $m\to\infty$.
Let $f\ge0$ be the modified logarithm, and stop at time $\theta$
when $R_S$ first reaches $v$ or one of the other stopping conditions
occurs. It\^o's formula and \eqref{eq:log-subset-proof} give
\[
 \mathbb E f(R_S(\theta))
 \le f(R_S(0))+C_\eta T.
\]
On the event that $R_S$ reaches $v$ first,
$f(R_S(\theta))=f(v)=\log(1/v)+O(1)$.
Since $f$ is nonnegative on the complementary event,
\[
\begin{aligned}
 &\bigl(\log(1/v)+O(1)\bigr)\\
 &\quad\times
 \mathbb P\{R_S\text{ reaches }v\text{ before the other stops}\}\\
 &\qquad\le f(R_S(0))+C_\eta T.
\end{aligned}
\]
Dividing by $f(v)$, which is positive for sufficiently small $v>0$,
gives
\begin{equation}\label{eq:collision-hitting-bound}
\begin{aligned}
 &\Prob\{R_S\text{ reaches }v\text{ before the other stopping times}\}\\
 &\hspace{2em}\le
 \frac{C_{\eta,T,X(0)}}{\log(1/v)+O(1)}.
\end{aligned}
\end{equation}
The bound is uniform in $m$. Let $m \rightarrow \infty$ and then let $v\downarrow0$. The group
spread has positive infimum (that can depend on the sample path) before $\min\{\zeta,\tau\}$ and
the additional stop. 
Set $\sigma=\min\{\zeta,\tau\}$. By the induction hypothesis,
for every group $K$ of $k+1$ particles, the function
$t\mapsto R_K(t)$ is bounded away from zero on $[0,\sigma)$
almost surely. Since there are only finitely many such
groups, these bounds hold simultaneously, and
\[
 c_{k+1}(\omega)
 :=
 \min_{|K|=k+1}\inf_{0\le t<\sigma(\omega)}R_K(t,\omega)>0
 \qquad\text{a.s.}
\]
This positive lower bound may depend on the path.

For each sufficiently large fixed integer $n$, apply the
preceding argument with $\eta=1/n$. Estimate~\eqref{eq:collision-hitting-bound} shows
that $R_S$ has positive infimum before $\sigma$ and the
additional stopping time, outside an event of probability
zero. These conclusions hold simultaneously for all such
$n$, because a countable union of events of probability
zero still has probability zero.
Outside this null set, we choose $n=n(\omega)$ such that
$1/n<c_{k+1}(\omega)$.
Every group of size $k+1$ then has
spread greater than $1/n$ throughout $[0,\sigma)$.
Therefore, the additional stopping time does not occur
before $\sigma$, and we obtain
\[
 \inf_{0\le t<\sigma}R_S(t)>0
 \qquad\text{a.s.}
\]
Applying this argument to the finitely many groups $S$
 of size $k$ completes the induction step. 
Continuing the induction to $k=2$, we conclude that every
pair distance is bounded away from zero on $[0,\sigma)$
almost surely since
$R_{\{i,j\}}=\frac14|X_i-X_j|^2$. 
The argument also covers $\delta_k=2$, as \eqref{eq:collision-hitting-bound} remains
valid in that case.

The center of mass is Brownian and $R\le b$ up to
$\sigma=\min\{\zeta,\tau\}$. Together with the positive lower bound
on all pair distances, this confines the solution to a compact subset
of the collision-free configuration space before $\sigma$, almost surely.
Local continuation therefore excludes $\zeta\le\tau$. The strong solution is defined on $[0,\tau]$, and its
spread satisfies \eqref{eq:radial} on this interval.

Let us choose $a_n\downarrow0$, $b_n\uparrow\infty$ and
$T_n\uparrow\infty$, with $0<a_n<R(0)<b_n$, and set
\[
 \tau_n=\min\{\tau_{a_n},\tau_{b_n},T_n\}.
\]
Let $\tau_0$ denote the first hitting time of zero by the
scalar process $R$ in \eqref{eq:radial}. The preceding
conclusion holds almost surely for every $n$. Since $R$
is continuous and strictly positive before $\tau_0$,
every compact subinterval of $[0,\tau_0)$ is contained
in $[0,\tau_n]$ for all sufficiently large $n$.
Therefore, almost surely, no proper subset of particles
collides before $\tau_0$.

\section{Fixed planar initial configurations}
\label{app:planar-starts}

We justify the use of the singular planar particle process for
the deterministic initial configurations considered in
Sec.~\ref{sec:radial-theory}. Throughout this appendix,
$d=2$, $N=6$, and $\kappa\in\{3.2,3.6,4\}$.

Let $Z=(Z_1,\ldots,Z_N)$ denote the diffusion constructed
in Ref.~\cite[Proposition~2 and Sec.~11]{FT}, and let
$\zeta_Z$ be its lifetime. Away from collisions, its dynamics
are
\[
 dZ_i(s)
 =
 -\frac{\theta}{N}
 \sum_{j\ne i}
 \frac{Z_i(s)-Z_j(s)}{|Z_i(s)-Z_j(s)|^2}\,ds
 +dB_i(s),
\]
where the $B_i$ are independent standard planar Brownian
motions. Under the change of time
\[
 X_i(t)=Z_i(2t),
 \qquad
 W_i(t)=\frac{1}{\sqrt{2}}B_i(2t),
\]
the processes $W_i$ are again independent standard planar
Brownian motions, and
\[
 dX_i(t)
 =
 -\frac{2\theta}{N}
 \sum_{j\ne i}
 \frac{X_i(t)-X_j(t)}{|X_i(t)-X_j(t)|^2}\,dt
 +\sqrt{2}\,dW_i(t).
\]
Thus the normalization agrees with
Eq.~\eqref{eq:particles} when $\theta=\kappa/2$.
The corresponding lifetime is $\zeta=\zeta_Z/2$.
This time change also applies to the Dirichlet-form
construction, which specifies the process through the
collisions permitted by its state space.

There is a corresponding difference in the normalization
of the group spread. For a configuration
$x=(x_1,\ldots,x_N)$ and a group $S$, write
\[
 \bar x_S=\frac{1}{|S|}\sum_{i\in S}x_i,
 \qquad
 \mathcal R_S(x)
 =
 \sum_{i\in S}|x_i-\bar x_S|^2.
\]
The quantity denoted by $R_S$ in Ref.~\cite{FT} is
$\mathcal R_S$, whereas our definition~\eqref{eq:spread}
gives $\mathcal R_S(x)=2R_S(x)$. In particular,
\[
 \mathcal R_S(Z(2t))=2R_S(t).
\]

For $k\ge2$, let $E_k$ be the set of configurations
$x\in(\mathbb R^2)^N$ such that $\mathcal R_S(x)>0$
for every group $S$ of $k$ particles. Equivalently,
$E_k$ consists of configurations with no coincident group
of $k$ or more particles. If $k>N$, the condition is empty,
so $E_k=(\mathbb R^2)^N$. In particular, $E_2$ consists of
configurations with pairwise distinct particle positions.
The state space in Ref.~\cite{FT} is $E_{k_0}$, where
\[
 k_0
 =
 \left\lceil\frac{2N}{\theta}\right\rceil
 =
 \left\lceil\frac{4N}{\kappa}\right\rceil.
\]
For the three couplings considered here,
\[
\begin{array}{c|ccc}
 \kappa & 3.2 & 3.6 & 4 \\ \hline
 \theta & 1.6 & 1.8 & 2 \\
 k_0 & 8 & 7 & 6
\end{array}
\]
Proposition~2 and the construction in Sec.~11 of
Ref.~\cite{FT} provide a process from every initial
configuration in $E_2$. The minimum pair distances for
the configurations with $\gamma=1$ and $\gamma=1.7$
in Eq.~\eqref{eq:subset-geometry} are $0.0944234$ and
$0.160520$, respectively. Both configurations therefore
belong to $E_2$.

For $\kappa=3.2$ and $\kappa=3.6$, we have $\theta<2$.
Proposition~3 of Ref.~\cite{FT} gives
\[
 \Prob_x(\zeta_Z=\infty)=1
 \qquad\text{for every }x\in E_2.
\]
Consequently, $\zeta=\infty$ for both couplings.
Here $\zeta$ denotes the lifetime of the diffusion.
Collisions allowed by its state space do not terminate
the process.

For $\kappa=4$, we have $\theta=2$ and $k_0=N=6$. Here $E_6$ is the state space of the diffusion, whereas
$E_2\subset E_6$ specifies the initial configurations
considered in our experiments. The assumption $X(0)\in E_2$
does not exclude subsequent partial collisions.
Our purpose is to establish the conclusion of
Proposition~16(ii) for every such initial configuration.
Proposition~16(ii) of Ref.~\cite{FT} states that, for
quasi-every initial configuration, the lifetime $\zeta_Z$
is finite almost surely and the limit
\[
 Z(\zeta_Z-):=\lim_{s\uparrow\zeta_Z}Z(s)
\]
exists in $(\mathbb R^2)^N\setminus E_6$ almost surely.
The qualification ``quasi-every'' means that an exceptional
set of zero capacity for the associated Dirichlet form
may be excluded. Such a set has Lebesgue measure zero,
but this statement alone does not cover a prescribed
deterministic initial configuration, so one has to be careful. Namely, let us show that the conclusion of Proposition~16(ii)
holds for every initial configuration $x\in E_2$,
following the argument underlying Lemma~28 of
Ref.~\cite{FT}.
Let $\mathcal A$ denote the event that $\zeta_Z<\infty$
and that $Z(\zeta_Z-)$ exists in
$(\mathbb R^2)^N\setminus E_6$. Set
\[
 q(y)=\Prob_y(\mathcal A^c),
 \qquad y\in E_6,
\]
with $q=0$ at the cemetery state. Proposition~16(ii)
implies that $q=0$ Lebesgue-almost everywhere in $E_6$.
For a fixed $x\in E_2$ and every $\varepsilon>0$,
Proposition~2 gives absolute continuity with respect to
Lebesgue measure of the subprobability distribution
\[
 \Prob_x\bigl(Z(\varepsilon)\in dy,\,
              \varepsilon<\zeta_Z\bigr).
\]
On $\{\varepsilon<\zeta_Z\}$, the event $\mathcal A$
is equivalent to the same event for the process restarted
at time $\varepsilon$: deleting this initial time interval
changes neither finiteness of the remaining lifetime nor
existence and location of the terminal limit. The Markov
property therefore yields
\[
\begin{aligned}
 &\Prob_x\bigl(\mathcal A^c,\,
               \varepsilon<\zeta_Z\bigr)\\
 &\qquad=
 \E_x\!\left[
   \mathbf 1_{\{\varepsilon<\zeta_Z\}}
   q(Z(\varepsilon))
 \right]
 =0.
\end{aligned}
\]
Continuity at the initial configuration gives
$\zeta_Z>0$ almost surely. Letting $\varepsilon\downarrow0$
along a sequence proves
$\Prob_x(\mathcal A)=1$ for every $x\in E_2$.
This establishes the required extension of
Proposition~16(ii) to the fixed initial configurations.
(Only the condition $N>\theta$ is needed for
Proposition~16 and Lemma~28 of Ref.~\cite{FT},
and it holds here.) 

Since $N=6$, the complement of $E_6$ consists precisely
of the configurations in which all six positions coincide.
After the change of time, there is therefore a finite
random point $x_*\in\mathbb R^2$ such that, almost surely,
\[
 \zeta<\infty,
 \qquad
 \lim_{t\uparrow\zeta}X_i(t)=x_*,
 \qquad i=1,\ldots,6.
\]
In particular, for every group $S$,
\[
 \lim_{t\uparrow\zeta}R_S(t)=0.
\]

It remains to check that each observation ends before
the lifetime of the process. Fix an observed group $S$
with
\[
 0<a_S<R_S(0)<b_S,
 \qquad 0<T<\infty,
\]
and define
\begin{equation}\label{eq:planar-group-stop}
 \tau_S=\min\{\tau_{a,S},\tau_{b,S},T\}.
\end{equation}
The hitting times in Eq.~\eqref{eq:stopping} are
understood to be taken over $0\le t<\zeta$, with the
infimum of the empty set equal to infinity.

On $\{\zeta>T\}$, we immediately have
$\tau_S\le T<\zeta$. On $\{\zeta\le T\}$, which can
occur only for $\kappa=4$, the limit
$R_S(t)\to0$ and the strict positivity of $a_S$ imply
that there exists $t_S<\zeta$ with $R_S(t_S)<a_S$.
Since $R_S$ is continuous and $R_S(0)>a_S$, it must
reach $a_S$ at some time no later than $t_S$. Hence
\[
 \tau_S\le\tau_{a,S}\le t_S<\zeta.
\]
An earlier arrival at $b_S$ only decreases $\tau_S$.
Thus
\[
 \tau_S<\zeta
 \qquad\text{almost surely}
\]
for every monitored group and every coupling considered
here. If $\mathcal S$ is the finite collection of monitored
groups, these conclusions hold simultaneously and give
\[
 \max_{S\in\mathcal S}\tau_S<\zeta
 \qquad\text{almost surely}.
\]
All recorded positive-level observations are therefore
determined while the particle positions remain defined.

For comparison, Ref.~\cite[Theorem~7]{FJ} constructs
ordinary weak solutions through pair collisions up to
the first collision involving at least three particles.
Its hypotheses include $N\ge3$, $\kappa<N$, and
independent initial positions with a common atomless
distribution of finite first moment. Its global existence
condition, in our normalization, is
\[
 \kappa\le\frac{4(N-2)}{N-1}.
\]
The prescribed deterministic configurations considered
here are covered directly by the construction of
Ref.~\cite{FT}.

Under its parameter hypotheses, including the
exclusion~\eqref{eq:tardy-exception},
Ref.~\cite[Theorem~8]{Tardy2026} establishes uniqueness
in law, the strong Markov property, and the Feller
property for its generalized solutions defined using
truncated drift integrals. The case $N=6$, $\kappa=3.6$
is excluded by~\eqref{eq:tardy-exception}, so that
theorem is not invoked for this coupling. The existence
and stopping arguments above nevertheless apply.

\section{Derivation and stopping of the anisotropy balance}
\label{app:anisotropy-balance}

We derive Eqs.~\eqref{eq:anisotropy-balance} and
\eqref{eq:integrated-shape} from the gyration tensor
$Q$ defined in Eq.~\eqref{eq:shape}. We first consider
the regularized interaction with a fixed $\varepsilon>0$.
The same calculation applies to the singular interaction
on any interval without collisions, with
$C_\varepsilon$ replaced by $C$.

Let
\[
 \widetilde W_i=W_i-\frac1N\sum_{j=1}^N W_j.
\]
These are the Brownian motions after subtraction of the
center of mass. Their coordinate covariations are
\[
 d\langle\widetilde W_{i,\alpha},
          \widetilde W_{j,\beta}\rangle_t
 =
 \left(\delta_{ij}-\frac1N\right)
 \delta_{\alpha\beta}\,dt.
\]
Here and below, $\delta_{\alpha\beta}$ denotes the
Kronecker delta. The pair drift contributions sum to zero, so the
interaction does not contribute to the motion of the
center of mass.

Applying It\^o's formula to
$Q=N^{-1}\sum_i y_i y_i^{\mathsf T}$ and symmetrizing
the pair interaction gives
\[
 dQ
 =
 \frac{N-1}{N}(2\Id-\kappa C_\varepsilon)\,dt+dM_Q.
\]
The matrix-valued local martingale has the representation
\[
 dM_Q
 =
 \frac{\sqrt2}{N}\sum_{i=1}^N
 \bigl(y_i\,dW_i^{\mathsf T}
       +dW_i\,y_i^{\mathsf T}\bigr).
\]
Indeed, the terms involving the average Brownian increment
cancel because $\sum_i y_i=0$. Consequently, independence
of the original Brownian motions gives
\begin{equation}\label{eq:tensor-covariance}
\begin{aligned}
 &d\langle (M_Q)_{\alpha\beta},
            (M_Q)_{\gamma\delta}\rangle\\
 &\quad=\frac2N\bigl(
       \delta_{\alpha\gamma}Q_{\beta\delta}
      +\delta_{\alpha\delta}Q_{\beta\gamma}\\
 &\hspace{42mm}
      +\delta_{\beta\gamma}Q_{\alpha\delta}
      +\delta_{\beta\delta}Q_{\alpha\gamma}
      \bigr)\,dt.
\end{aligned}
\end{equation}

Set
\[
 H=\operatorname{tr}Q,
 \qquad
 G=\operatorname{tr}(Q^2).
\]
Taking the trace of the tensor equation gives the
equation for $H$. For $G$, It\^o's formula gives
\[
 dG
 =
 2\operatorname{tr}(Q\,dQ)
 +\sum_{\alpha,\beta}
   d\langle(M_Q)_{\alpha\beta}\rangle.
\]
The last term is determined by
Eq.~\eqref{eq:tensor-covariance}:
\[
 \sum_{\alpha,\beta}
 d\langle(M_Q)_{\alpha\beta}\rangle
 =
 \frac{4(d+1)}N H\,dt.
\]
The Brownian contribution from
$2\operatorname{tr}(Q\,dQ)$ is
$4(N-1)H\,dt/N$. Adding these two contributions explains
the coefficient $4(N+d)/N$ in the drift of $G$.

The martingale parts of $H$ and $G$ are
\[
\begin{aligned}
 dM_H
 &=\frac{2\sqrt2}{N}
   \sum_{i=1}^N y_i\cdot dW_i,\\
 dM_G
 &=\frac{4\sqrt2}{N}
   \sum_{i=1}^N (Qy_i)\cdot dW_i.
\end{aligned}
\]
Using $\sum_i y_i y_i^{\mathsf T}=NQ$, we obtain
\begin{equation}\label{eq:trace-calculus}
\begin{aligned}
 dH={}&\frac{N-1}{N}
       (2d-\kappa\operatorname{tr}C_\varepsilon)\,dt
       +dM_H,\\
 dG={}&\frac{4(N+d)}N H\,dt+dM_G\\
      &-\frac{2\kappa(N-1)}N
        \operatorname{tr}(QC_\varepsilon)\,dt,\\
 d\langle M_H\rangle
     ={}&\frac{8H}N\,dt,\\
 d\langle M_G,M_H\rangle
     ={}&\frac{16G}N\,dt,\\
 d\langle M_G\rangle
     ={}&\frac{32}N\operatorname{tr}(Q^3)\,dt.
\end{aligned}
\end{equation}

The normalization of $Q$ requires accounting for both
the drift and the martingale part of $H$. Write
\[
 F=\frac{G}{H^2}
   =\operatorname{tr}(\widehat Q^2).
\]
On $\{H>0\}$, It\^o's formula yields
\[
\begin{aligned}
 dF={}&H^{-2}\,dG-2GH^{-3}\,dH\\
     &+3GH^{-4}\,d\langle M_H\rangle
       -2H^{-3}\,d\langle M_G,M_H\rangle.
\end{aligned}
\]
Substituting Eq.~\eqref{eq:trace-calculus}, the Brownian
part of its drift is
\[
 \frac4{NH}
 \left[N+d-(d(N-1)+2)F\right].
\]
Since $NH=2R$, this becomes
\begin{equation}\label{eq:normalised-brownian-drift}
 \frac2R
 \left[N+d-(d(N-1)+2)
       \operatorname{tr}(\widehat Q^2)\right].
\end{equation}
The interaction part is
\begin{equation}\label{eq:normalised-interaction-drift}
 \frac{\kappa(N-1)}R
 \left[
   \operatorname{tr}C_\varepsilon\,
   \operatorname{tr}(\widehat Q^2)
   -\operatorname{tr}(C_\varepsilon\widehat Q)
 \right].
\end{equation}
In particular, the factor $\operatorname{tr}C_\varepsilon$
comes from the interaction contribution to
$-2GH^{-3}\,dH$. It accounts for the change in the
normalizing quantity $H$. For the singular interaction,
$\operatorname{tr}C=1$ on configurations without collisions.
For the modified interaction, this trace need not equal one.

For $\kappa=0$, the Brownian drift is consistent with
the Euclidean shape diffusion studied by
Kendall~\cite{Kendall1990}. His Brownian coefficient is one,
and his size variable is
$\sum_i|y_i|^2=2R$. Thus his rescaled time agrees with
Eq.~\eqref{eq:rescaled-time}, while our Brownian coefficient
$\sqrt2$ doubles the drift and covariance rates in that
time variable.

Since
\[
 \mathcal A=\frac{dF-1}{d-1},
\]
multiplying the two drift terms by $d/(d-1)$ gives
the rates $B$ and $I$ in Eq.~\eqref{eq:anisotropy-rates}.
For the Brownian term, this uses
\[
 \mathcal A_*=\frac{d+2}{d(N-1)+2},
\]
as in Eq.~\eqref{eq:brownian-anisotropy}.
We therefore obtain the pathwise identity
\eqref{eq:anisotropy-pathwise}.

The martingale part can also be written explicitly:
\[
\begin{aligned}
 dM_{\mathcal A}
 &=\frac{d}{d-1}
   \left(H^{-2}\,dM_G-2GH^{-3}\,dM_H\right)\\
 &=\frac{2\sqrt2\,d}{(d-1)R}
   \sum_{i=1}^N
   \bigl[(\widehat Q-F\Id)y_i\bigr]\cdot dW_i.
\end{aligned}
\]
Its quadratic variation follows from independence of
the $W_i$ and the identity
$\sum_i y_i y_i^{\mathsf T}=2R\widehat Q$:
\begin{equation}\label{eq:anisotropy-variation}
 d\langle M_{\mathcal A}\rangle_t
 =
 \frac{16d^2}{(d-1)^2R}
 \left[
   \operatorname{tr}(\widehat Q^3)
   -\left(\operatorname{tr}(\widehat Q^2)\right)^2
 \right]dt.
\end{equation}
All quantities on the right are evaluated at time $t$.

To bound this expression, let $q_1,\ldots,q_d$ be the
eigenvalue fractions in Eq.~\eqref{eq:eigenfractions}.
They are nonnegative and sum to one. Since
$F=\sum_jq_j^2$, we have
\[
 \operatorname{tr}(\widehat Q^3)-F^2
 =
 \sum_{j=1}^d q_j(q_j-F)^2
 \ge0.
\]
Moreover,
\[
 \operatorname{tr}(\widehat Q^3)-F^2
 \le\sum_{j=1}^d q_j^3\le1.
\]
Thus the quadratic-variation rate is bounded whenever
$R$ is bounded away from zero.

Let
\[
 \tau=\min\{\tau_a,\tau_b,T\},
 \qquad
 0<a<R(0)<b,
 \qquad T<\infty,
\]
as in Eq.~\eqref{eq:shape-observation}.
By continuity, $R(t)\ge a$ for $0\le t\le\tau$.
Equation~\eqref{eq:anisotropy-variation} therefore gives
\begin{equation}\label{eq:stopped-variation-bound}
 \E\langle M_{\mathcal A}\rangle_\tau
 \le\frac{16d^2T}{(d-1)^2a}<\infty.
\end{equation}
It follows that
$M_{\mathcal A}^{\tau}(t):=M_{\mathcal A}(t\wedge\tau)$
is a square-integrable martingale
\cite[Chap.~IV]{RY}.
More explicitly, localization and the It\^o isometry
give a uniform second-moment bound for the localized
stochastic integrals. They are therefore uniformly
integrable, so their martingale property and zero
expectation pass to the limit. Since
$M_{\mathcal A}(0)=0$, we obtain
\[
 \E M_{\mathcal A}(t\wedge\tau)=0
 \qquad\text{for every }t\ge0.
\]

The drift terms are integrable as well. Indeed,
$0\le\mathcal A,\mathcal A_*\le1$, while
$\widehat Q$ and $C_\varepsilon$ are positive
semidefinite and satisfy
\[
 \operatorname{tr}\widehat Q=1,
 \qquad
 0\le\operatorname{tr}C_\varepsilon\le1.
\]
Consequently,
\[
\begin{gathered}
 0\le\operatorname{tr}C_\varepsilon\,
       \operatorname{tr}(\widehat Q^2)\le1,\\
 0\le\operatorname{tr}(C_\varepsilon\widehat Q)\le1.
\end{gathered}
\]
The explicit bounds before $\tau$ are therefore
\[
 |B|\le\frac{2[d(N-1)+2]}a,
 \qquad
 |I|\le\frac{d\kappa(N-1)}{(d-1)a}.
\]

Integrating Eq.~\eqref{eq:anisotropy-pathwise} up to
$t\wedge\tau$ and taking expectations now gives
\[
 \E[\mathcal A(t\wedge\tau)-\mathcal A_0]
 =
 \E\int_0^{t\wedge\tau}(B(v)+I(v))\,dv,
\]
which is Eq.~\eqref{eq:integrated-shape}.
The drift bounds justify Fubini's theorem, so
\[
\begin{aligned}
 &\E[\mathcal A(t\wedge\tau)-\mathcal A_0]\\
 &\qquad=
 \int_0^t
 \E\!\left[
   \mathbf1_{\{v<\tau\}}(B(v)+I(v))
 \right]\,dv.
\end{aligned}
\]
The integrand is defined to be zero after $\tau$.
The stopped mean is therefore absolutely continuous,
and its derivative equals the integrand for almost
every $t$.

For fixed $\varepsilon>0$, the modified particle drift
is globally Lipschitz. The function $\mathcal A$ is
smooth in the particle coordinates wherever $R>0$,
including at partial collisions. The preceding use
of It\^o's formula and the stopping argument therefore
remain valid through such collisions.

For the singular interaction under
condition~\eqref{eq:collision-range},
Appendix~\ref{app:collision-control} provides the
collision-free solution throughout the observation
interval. The same proof then applies with
$C_\varepsilon=C$ and $\operatorname{tr}C=1$.
Substitution of the resulting drift rates into the
derivative of the stopped mean proves
Eq.~\eqref{eq:anisotropy-balance} for almost every $t$.

\section{Equilibrium and convergence of the normalized configuration}
\label{app:angular-equilibrium}

We prove the statement in Sec.~\ref{sec:angular-equilibrium}.
Throughout this appendix $d=3$ and $N\ge3$. We first check
normalizability for $\kappa\ge0$, then impose
\eqref{eq:collision-range} for the dynamical conclusions. The centered configuration space
and its collision-free unit sphere are
\begin{equation}\label{eq:angular-domain}
\begin{aligned}
 H&=\{y\in(\mathbb R^3)^N:\ \textstyle\sum_i y_i=0\},\\
 D&=3(N-1),\\
 \Omega&=\{u\in H:|u|=1,\ u_i\ne u_j\ (i\ne j)\}.
\end{aligned}
\end{equation}
The centered space $H$ has dimension $D$. The logarithmic potential on $H$ and the angular density before
normalization are
\begin{equation}\label{eq:angular-potential}
 \Phi(y)=\frac\kappa N\sum_{i<j}\log|y_i-y_j|,
 \qquad w(u)=e^{-\Phi(u)}.
\end{equation}
Writing $\varrho=|y|=\sqrt{2R}$, the centered generator obtained
from Eq.~\eqref{eq:particles} is
\begin{equation}\label{eq:polar-generator}
\begin{gathered}
 \partial_{\varrho\varrho}
 +\frac{\delta_N-1}{\varrho}\partial_\varrho
 +\varrho^{-2}\mathcal L,\\
 \mathcal L=\Delta_{\Omega}-\nabla_{\Omega}\Phi\cdot\nabla_{\Omega}.
\end{gathered}
\end{equation}
Here $\nabla_\Omega$ and $\Delta_\Omega$ are the gradient and Laplace--Beltrami operator on the unit sphere, restricted to $\Omega$.
The identity follows from
$\Phi(\varrho u)=\Phi(u)+\kappa(N-1)\log\varrho/2$ and
the polar form of the Euclidean Laplacian on $H$.
The factor $\varrho^{-2}$ gives the rescaled time
\eqref{eq:rescaled-time}. It also determines the exponent
$-\kappa/N$ in Eq.~\eqref{eq:angular-equilibrium}.

We check integrability by the cluster decomposition used for the
planar density in Ref.~\cite[Appendix~A, Propositions~A.1 and~A.3]{FT}.
For a cluster of $k<N$ particles, the centered internal coordinates
have dimension $3(k-1)$. If their radius is $r$, their radial
factor in the integral of $w$ is
\begin{equation}\label{eq:cluster-integrability}
 r^{\delta_k-1}\,dr,\qquad
 \delta_k=(k-1)\left(3-\frac{\kappa k}{2N}\right).
\end{equation}
The angular factors are locally integrable by induction in $k$:
on a cluster's unit sphere only smaller clusters can coincide;
their internal coordinates are independent local coordinates,
and distances between distinct clusters stay positive. This also
handles simultaneous and nested collisions. The conditions
$\delta_k>0$ for all $2\le k<N$ are therefore sufficient.
They reduce to $\kappa<6N/(N-1)$. A configuration with exactly
$N-1$ coincident particles gives the necessary condition by
the same radial integral. Total coincidence is excluded by
$\sum_i u_i=0$ and $|u|=1$. This proves
Eq.~\eqref{eq:angular-integrability}, independently of the stronger
dynamical assumption \eqref{eq:collision-range}.

The local diffusion with generator $\mathcal L$ has smooth
coefficients on $\Omega$. The spread of a proper group in
normalized coordinates is
\begin{equation}\label{eq:angular-group-spread}
 r_S=\frac12\sum_{i\in S}|u_i-\bar u_S|^2,
 \qquad \bar u_S=\frac1k\sum_{i\in S}u_i,
 \quad k=|S|.
\end{equation}

To compute the action of the angular generator on
$-\log r_S$, we first record the identities
\[
 \mathcal L r_S
 =\delta_k+D_S^{\rm out}(u)-2\delta_N r_S,
 \qquad
 |\nabla_\Omega r_S|^2=2r_S-4r_S^2.
\]
The first identity follows by applying the centered particle
generator to the homogeneous function
$R_S(\varrho u)=\varrho^2r_S(u)$ and using
\eqref{eq:polar-generator}. For the second, the squared norm
of the ambient gradient of $R_S$ at $u$ is $2r_S$,
and its radial component is $2r_Su$.
The chain rule therefore gives
\begin{equation}\label{eq:angular-log-spread}
 \mathcal L(-\log r_S)
 =\frac{2-\delta_k}{r_S}
  -\frac{D_S^{\rm out}(u)}{r_S}+2\delta_N-4.
\end{equation}
Here $D_S^{\rm out}(u)$ is the contribution
\eqref{eq:outside-subset} evaluated at $u$.

We now apply the localization argument of
Appendix~\ref{app:collision-control} in angular time.
Let $\zeta$ be the maximal lifetime of the local angular
diffusion, and let $\zeta_m\uparrow\zeta$ be its exit times
from an increasing sequence of relatively compact open
subsets exhausting $\Omega$. Fix $s_0<\infty$.
We prove by descending induction in $k$ that every
$k$-particle spread has positive infimum on
$[0,s_0\wedge\zeta)$. The induction starts with the entire
configuration, whose spread is identically $1/2$.

Suppose the assertion holds for all groups of $k+1$
particles. For $\eta>0$, stop additionally at
\[
 \sigma_\eta
 =
 \inf\left\{s<\zeta:
       \min_{|K|=k+1}r_K(u(s))\le\eta\right\}.
\]
Before this time, the same geometric estimate as in
Appendix~\ref{app:collision-control} gives
\[
 |D_S^{\rm out}(u)|\le C_\eta r_S
 \qquad\text{when }r_S\le\eta/4.
\]
Indeed,
\[
 r_{S\cup\{j\}}
 =r_S+\frac{k}{2(k+1)}|u_j-\bar u_S|^2,
 \qquad j\notin S,
\]
keeps outside particles separated from the small group,
and the cancellation
$\sum_{i\in S}(u_i-\bar u_S)=0$ yields the estimate.

Choose a nonnegative smooth function $f_\eta$ on
$(0,\infty)$ which equals $-\log r$ plus a constant for
$r\le\eta/8$ and is constant for $r\ge\eta/4$.
Since $\delta_k\ge2$,
\eqref{eq:angular-log-spread} and the preceding identities
imply
\[
 \mathcal L(f_\eta\circ r_S)\le C_\eta
\]
before $\sigma_\eta$, uniformly in the compact
exhaustion. In particular, when $\delta_k=2$, the
singular term $(2-\delta_k)/r_S$ vanishes, so the same
upper bound remains valid.

Apply It\^o's formula up to
$\zeta_m\wedge\sigma_\eta\wedge s_0$ and the first
arrival of $r_S$ at $v>0$. Nonnegativity of $f_\eta$
gives
\[
 \Prob\!\left(
 r_S\text{ reaches }v
 \text{ before }\zeta_m\wedge\sigma_\eta\wedge s_0
 \right)
 \le
 \frac{f_\eta(r_S(u_0))+C_\eta s_0}{f_\eta(v)}.
\]
Letting $m\to\infty$ and then $v\downarrow0$ shows
that $r_S$ has positive infimum before the additional
stopping time. To remove this localization, set $\eta=1/n$.
The induction hypothesis gives a positive random lower
bound for all $(k+1)$-particle spreads simultaneously.
Outside a single null set for the countable choices of
$n$, one can therefore choose $n$ so large that
$\sigma_{1/n}$ does not occur before $s_0\wedge\zeta$.
This completes the induction.

For $k=2$, the identity
$r_{\{i,j\}}=|u_i-u_j|^2/4$ shows that all pair
distances remain bounded away from zero on
$[0,s_0\wedge\zeta)$. The trajectory consequently
remains in a compact subset of $\Omega$.
The continuation theorem for diffusions with smooth
coefficients excludes $\zeta\le s_0$.
Since $s_0$ is arbitrary, the angular diffusion exists
for all $s\ge0$ from every $u_0\in\Omega$.

The generator has the divergence form
\[
 \mathcal L
 =w^{-1}\operatorname{div}_{\Omega}
       (w\nabla_{\Omega}).
\]
The density $w$ is smooth and strictly positive on
$\Omega$, although it is singular at the removed
collision sets. With
$d\pi_\kappa=\pi_\kappa(u)\,d\sigma(u)$, consider
\begin{equation}\label{eq:angular-energy}
 \mathcal E(f,g)
 =
 \int_\Omega
 \nabla_\Omega f\cdot\nabla_\Omega g\,d\pi_\kappa,
 \qquad f,g\in C_c^\infty(\Omega).
\end{equation}
This form is closable. Its closure in the norm
\[
 \left(
 \|f\|_{L^2(\pi_\kappa)}^2+\mathcal E(f,f)
 \right)^{1/2}
\]
determines the nonnegative Friedrichs realization
$A_F$ of $-\mathcal L$ and the symmetric semigroup
$P_s=e^{-sA_F}$.

The weighted-manifold construction in
Ref.~\cite[Theorems~2.2, 3.3 and 8.1--8.2]{Grigoryan2006}
provides a smooth heat kernel and the associated
minimal diffusion. On each relatively compact open
subset of $\Omega$, this diffusion and the angular
diffusion constructed above have the same smooth
generator. Local uniqueness identifies their laws
up to exit, and an exhaustion identifies the minimal
diffusion on its full lifetime. The noncollision
argument yields existence of the process for every $s\ge0 $.
Consequently,
\[
 P_s1(u)=1,
 \qquad s\ge0,\quad u\in\Omega;
\]
see also Ref.~\cite[Lemma~8.5]{Grigoryan2006}.
Symmetry now gives, for bounded measurable $f$,
\begin{equation}\label{eq:angular-invariance}
 \int_\Omega P_sf\,d\pi_\kappa
 =
 \langle P_s1,f\rangle_{L^2(\pi_\kappa)}
 =
 \int_\Omega f\,d\pi_\kappa.
\end{equation}
Thus $\pi_\kappa$ is invariant and the diffusion is
reversible.

The space $\Omega$ is connected: removing the finite
collection of collision sets, each of codimension
three, does not disconnect the centered unit sphere.
Since $\pi_\kappa$ is a probability measure,
$1\in L^2(\pi_\kappa)$. Conservativity implies
$1\in D(A_F)$ and $A_F1=0$. Conversely, if
$A_Ff=0$, then
\[
 \mathcal E(f,f)
 =\|A_F^{1/2}f\|_{L^2(\pi_\kappa)}^2=0.
\]
Hence $f$ has zero weak gradient and is constant
on the connected manifold $\Omega$. Therefore
$\ker A_F=\operatorname{span}\{1\}$.
The spectral theorem yields
\[
 P_sf\longrightarrow\int_\Omega f\,d\pi_\kappa
 \quad\text{in }L^2(\pi_\kappa)
 \qquad(s\to\infty).
\]
This conclusion does not require a spectral gap.

To pass from $L^2$ convergence to a deterministic
initial configuration, fix $u_0\in\Omega$ and
$s_0>0$. Write $p_s(u,v)$ for the heat kernel
relative to $\pi_\kappa$. Symmetry and the semigroup
identity give
\begin{equation}\label{eq:angular-point-start}
 \int_\Omega p_{s_0}(u_0,v)^2\,d\pi_\kappa(v)
 =
 p_{2s_0}(u_0,u_0)<\infty,
\end{equation}
as in Ref.~\cite[Eq.~(3.12)]{Grigoryan2006}.
Finiteness follows from smoothness of the heat
kernel at positive times.

Thus $g=p_{s_0}(u_0,\cdot)$ belongs to
$L^2(\pi_\kappa)$, and conservativity gives
$\int g\,d\pi_\kappa=1$.
For $s>s_0$, symmetry and the semigroup identity
also give
\[
 p_s(u_0,\cdot)=P_{s-s_0}g.
\]
Consequently,
\[
 \|p_s(u_0,\cdot)-1\|_{L^1(\pi_\kappa)}
 \le
 \|P_{s-s_0}g-1\|_{L^2(\pi_\kappa)}
 \longrightarrow0.
\]
With total variation defined as the supremum of
the difference over measurable events, this proves
\begin{equation}\label{eq:angular-tv-limit}
 \|\operatorname{Law}_{u_0}(u(s))
       -\pi_\kappa\|_{\rm TV}
 =
 \frac12\|p_s(u_0,\cdot)-1\|_{L^1(\pi_\kappa)}
 \longrightarrow0.
\end{equation}
The argument applies to every $u_0\in\Omega$.

If $\nu$ is another invariant probability measure,
then, for every bounded measurable $f$,
\[
 \int_\Omega f\,d\nu
 =
 \int_\Omega P_sf\,d\nu
 \longrightarrow
 \int_\Omega f\,d\pi_\kappa
\]
by pointwise convergence and dominated convergence.
Hence $\nu=\pi_\kappa$.
Since $\mathcal A$ is bounded,
\eqref{eq:angular-tv-limit} also proves
Eq.~\eqref{eq:angular-mean-limit}.

Finally, the drift and quadratic-variation rates
of $\mathcal A$ in angular time are obtained by
multiplying their physical-time rates by $2R$.
Both resulting rates are bounded on $\Omega$.
The localized It\^o martingale is therefore square
integrable on every finite angular-time interval.
Starting the process with distribution $\pi_\kappa$
and taking expectations justifies
Eq.~\eqref{eq:equilibrium-shape-balance}.

The independent radial and angular construction
can be made explicit, as in
Ref.~\cite[Proposition~10]{FT}.
Fix a deterministic centered initial configuration
$y_0=\varrho_0u_0$, with $\varrho_0>0$ and
$u_0\in\Omega$. Let $U$ be the angular diffusion
with generator $\mathcal L$ and initial state $u_0$.
Independently, let $\varrho$ solve
\[
 d\varrho_t
 =
 \sqrt2\,dB_t+\frac{\delta_N-1}{\varrho_t}\,dt,
 \qquad \varrho(0)=\varrho_0,
\]
up to its first arrival at zero, denoted by
$\sigma_0$. Set
\[
 s(t)=\int_0^t\frac{dv}{\varrho_v^2},
 \qquad
 Y_t=\varrho_tU_{s(t)},
 \qquad 0\le t<\sigma_0.
\]
The generator of $Y$ is the centered particle
generator \eqref{eq:polar-generator}.
Its paths have no pair collisions before
$\sigma_0$. Local uniqueness for the particle
equation away from collisions therefore identifies
its law with that of the centered configuration
obtained from Eq.~\eqref{eq:particles}, up to
total collision.

It\^o's formula gives
\[
 d\log\varrho_t
 =
 \frac{\sqrt2}{\varrho_t}\,dB_t
 +\frac{\delta_N-2}{\varrho_t^2}\,dt.
\]
After the time change, this becomes
\begin{equation}\label{eq:radial-log-time}
 \log\varrho_t
 =
 \log\varrho_0+(\delta_N-2)s(t)
 +\sqrt2\,\beta_{s(t)},
\end{equation}
where $\beta$ is a standard Brownian motion.

We claim that $s(t)\to\infty$ as
$t\uparrow\sigma_0$, with $t\to\infty$ when
$\sigma_0=\infty$. A finite limiting value of
$s(t)$ would imply, by
\eqref{eq:radial-log-time}, that $\varrho_t$
converges to a finite positive limit.
If $\sigma_0<\infty$, this contradicts arrival
at zero. If $\sigma_0=\infty$, the positive
limiting value of $\varrho_t^{-2}$ forces its
time integral to diverge.
Thus the angular process describes the normalized
configuration for every rescaled time $s\ge0$.

The independent processes in this construction
are $(U_s)_{s\ge0}$ and the radial path.
The normalized configuration at physical time
$t$ is $U_{s(t)}$, whose time argument depends
on that path.

For the stopping time
$\tau=\min\{\tau_a,\tau_b,T\}$, both $\tau$ and
$s(\tau)$ depend only on the radius, since
$R=\varrho^2/2$.
Therefore, for every fixed $s\ge0$ and bounded
Borel function $f$ on $\Omega$,
\[
 \E\!\left[
 f(U_s)\mathbf1_{\{s(\tau)\ge s\}}
 \right]
 =
 \E[f(U_s)]\,\Prob(s(\tau)\ge s).
\]
Whenever $\Prob(s(\tau)\ge s)>0$, division by
this probability yields
Eq.~\eqref{eq:angular-observation-law}.

With a fixed modification radius $\varepsilon$, the angular
interaction instead contains
\begin{equation}\label{eq:angular-modification}
 \frac{u_i-u_j}{\max\{|u_i-u_j|^2,\varepsilon^2/(2R)\}}.
\end{equation}
The additional dependence on $R$ limits
Eqs.~\eqref{eq:angular-tv-limit} and
\eqref{eq:angular-observation-law} to the singular model.

\section{Direct integration of the six-particle equilibrium mean}
\label{app:direct-integration}

For $N=6$, $d=3$, we evaluate the mean relative anisotropy
$\E_{\pi_\kappa}\mathcal A$ using the density
\eqref{eq:angular-equilibrium} and the observable
\eqref{eq:anisotropy}. The normalized positions $u_i$
\eqref{eq:rescaled-time} lie on a fourteen-dimensional sphere.
The numerator and normalizing integral are calculated separately;
their ratio determines the mean.

To integrate the product of inverse pair distances, we
introduce auxiliary weights $z_{ij}$, one for each of
the fifteen particle pairs. These weights are averaged
with respect to a Dirichlet probability distribution.
A Dirichlet distribution with positive parameters
$\alpha_\ell$ has density proportional to
$\prod_\ell z_\ell^{\alpha_\ell-1}$ on the simplex
$z_\ell\ge0$, $\sum_\ell z_\ell=1$.

Each pair weight $z_{ij}$ is assigned the parameter
$\alpha=\kappa/12$, corresponding to
\[
 |u_i-u_j|^{-\kappa/6}
 =
 \bigl(|u_i-u_j|^2\bigr)^{-\alpha}.
\]
For $\kappa=5.6$, we also introduce a weight $z_0$.
It corresponds to multiplying the integrand by
$(\sum_i|u_i|^2)^{-\alpha_0}=1$ on the centered unit
sphere. The parameters and simplex constraint are
\begin{equation}\label{eq:direct-parameters}
 \begin{gathered}
 \alpha=\dfrac{\kappa}{12},
 \qquad
 \alpha_0=\dfrac{15}{2}-15\alpha,\\
 z_0+\sum_{i<j}z_{ij}=1.
 \end{gathered}
\end{equation}
Thus, at $\kappa=5.6$, the fifteen pair parameters
equal $7/15$ and the additional parameter is
$\alpha_0=1/2$. The normalized Dirichlet density is
\[
 \frac{\Gamma(15/2)}
      {\Gamma(\alpha_0)\Gamma(\alpha)^{15}}\,
 z_0^{\alpha_0-1}
 \prod_{i<j}z_{ij}^{\alpha-1}.
\]

At $\kappa=6$, the fifteen pair parameters already
equal $1/2$ and sum to $15/2$. We therefore omit
$z_0$ and use the Dirichlet distribution on
$\sum_{i<j}z_{ij}=1$ with these fifteen parameters.
The sum of the retained parameters is consequently
$15/2$ in both cases. This is half the dimension of
the centered configuration space, which permits
the Gaussian reduction below.

The quadratic form associated with these weights defines the
operator $\mathsf M(z)$ on the five-dimensional centered space
\[
 V=\left\{v\in\mathbb R^6:\sum_i v_i=0\right\}
\]
by
\begin{equation}\label{eq:direct-matrix}
 v^{\mathsf T}\mathsf M(z)v
 =
 \sum_{i<j}z_{ij}(v_i-v_j)^2
 +z_0\sum_i v_i^2.
\end{equation}
Here $z_0=0$ at $\kappa=6$. Determinants, inverses and
eigenvalues are taken in an orthonormal basis of $V$
for its inherited Euclidean inner product.
All retained Dirichlet weights are positive almost surely,
so $\mathsf M(z)$ is positive definite on $V$,
including when $z_0=0$.

For a centered configuration $y=(y_1,\ldots,y_6)$,
with $y_i\in\mathbb R^3$, write
\[
 q_z(y)
 =
 \sum_{i<j}z_{ij}|y_i-y_j|^2
 +z_0\sum_i|y_i|^2.
\]
This quadratic form acts on the fifteen-dimensional space
$H=V\otimes\mathbb R^3$. Its restriction to each spatial
coordinate is $\mathsf M(z)$, and hence the determinant
of its operator on $H$ is $[\det\mathsf M(z)]^3$.

We first explain the normalization in the Dirichlet
representation. For positive numbers $a_\ell$ and positive
parameters $\alpha_\ell$, the normalized Dirichlet
distribution satisfies
\[
 \prod_\ell a_\ell^{-\alpha_\ell}
 =
 \E_z\left[
 \left(\sum_\ell z_\ell a_\ell\right)^{
                   -\sum_\ell\alpha_\ell}
 \right].
\]
Indeed, this identity follows by writing each negative
power as a gamma integral, setting $t_\ell=r z_\ell$,
and integrating in $r=\sum_\ell t_\ell$.
The factor
$\Gamma(\sum_\ell\alpha_\ell)/\prod_\ell\Gamma(\alpha_\ell)$
is already included in the Dirichlet probability density.

Apply this identity to
$a_{ij}=|u_i-u_j|^2$ and, when present,
$a_0=\sum_i|u_i|^2=1$.
Since the retained parameters in
\eqref{eq:direct-parameters} sum to $15/2$, we obtain
\[
 w_\kappa(u)
 :=
 \prod_{i<j}|u_i-u_j|^{-\kappa/6}
 =
 \E_z\left[q_z(u)^{-15/2}\right].
\]
At $\kappa=6$, this expectation uses only the fifteen
pair weights; the auxiliary coordinate $z_0$ is omitted.
The exponent $15/2$ is half the dimension of $H$,
which permits the following Gaussian reduction.

Fix $z$, and let $Y$ be a Gaussian vector on $H$
whose three spatial coordinate vectors are independent,
each with covariance $\mathsf M(z)^{-1}$ on $V$.
Its density with respect to Euclidean volume on $H$ is
\[
 (2\pi)^{-15/2}[\det\mathsf M(z)]^{3/2}
 \exp\left(-\frac12q_z(y)\right).
\]
In polar coordinates $y=ru$, the radial integral is
\[
 \int_0^\infty
 r^{14}\exp\left(-\frac12r^2q_z(u)\right)\,dr
 =
 2^{13/2}\Gamma(15/2)\,q_z(u)^{-15/2}.
\]
Consequently, the direction $Y/|Y|$ has density
\[
 \frac{[\det\mathsf M(z)]^{3/2}}{\omega_{14}}
 q_z(u)^{-15/2},
 \qquad
 \omega_{14}=\frac{2\pi^{15/2}}{\Gamma(15/2)},
\]
with respect to sphere surface measure.
Here $\omega_{14}$ is the area of the unit sphere in $H$.

Define
\[
 J(z)
 =
 \E\left[
 \mathcal A\left(\frac{Y}{|Y|}\right)
 \,\middle|\,z
 \right].
\]
The preceding density gives
\[
 \int_\Omega q_z(u)^{-15/2}\,d\sigma(u)
 =
 \omega_{14}[\det\mathsf M(z)]^{-3/2}
\]
and
\[
 \begin{aligned}
 &\int_\Omega
 \mathcal A(u)q_z(u)^{-15/2}\,d\sigma(u)\\
 &\qquad=
 \omega_{14}[\det\mathsf M(z)]^{-3/2}J(z).
 \end{aligned}
\]
The removed collision sets have zero surface measure
and do not affect these integrals.
Hence
\[
 Z_\kappa
 =
 \omega_{14}\,
 \E_z\left[[\det\mathsf M(z)]^{-3/2}\right]
\]
and
\[
 \begin{aligned}
 &\int_\Omega\mathcal A(u)w_\kappa(u)\,d\sigma(u)\\
 &\qquad=
 \omega_{14}\,
 \E_z\left[[\det\mathsf M(z)]^{-3/2}J(z)\right].
 \end{aligned}
\]
These quantities are finite by
\eqref{eq:angular-integrability}.
Taking their ratio cancels the sphere-area factor and gives
\begin{equation}\label{eq:direct-mean}
 \E_{\pi_\kappa}\mathcal A
 =
 \dfrac{
 \E_z\!\left[[\det\mathsf M(z)]^{-3/2}J(z)\right]}
 {\E_z\!\left[[\det\mathsf M(z)]^{-3/2}\right]}.
\end{equation}

We next reduce $J(z)$ to a one-dimensional integral.
Throughout this calculation $z$ is fixed.
Choose an orthonormal eigenbasis of
$\mathsf M(z)^{-1}$, with eigenvalues $c_1,\ldots,c_5$.
In this basis the Gaussian configuration is represented
by five independent vectors
\[
 g_j\sim N(0,c_j I_3),
 \qquad j=1,\ldots,5.
\]
Set
\[
 L_j=|g_j|^2,\qquad
 T=\sum_{j=1}^5L_j,\qquad
 S=\sum_{j=1}^5g_jg_j^{\mathsf T}.
\]
Orthogonality of the change of basis preserves the
second-moment tensor. Thus
\[
 \widehat Q=\frac{S}{T},
 \qquad
 \mathcal A
 =
 \frac{3\,\operatorname{tr}(S^2)/T^2-1}{2}.
\]
The factor $1/N$ in the definition of $Q$ cancels
when $Q$ is divided by its trace.

Conditionally on $L_1,\ldots,L_5$, write
$g_j=\sqrt{L_j}\,n_j$. The directions $n_j$ are
independent and uniform on the unit sphere in
$\mathbb R^3$. For $j\ne k$,
\[
 \E[(n_j\cdot n_k)^2]=\frac13.
\]
It follows that
\[
 \begin{aligned}
 \E[\operatorname{tr}(S^2)\mid L_1,\ldots,L_5]
 &=
 \sum_jL_j^2+\frac23\sum_{j<k}L_jL_k\\
 &=
 \frac13T^2+\frac23\sum_jL_j^2.
 \end{aligned}
\]
Substitution into the anisotropy formula cancels its
constant term and gives
\[
 \E[\mathcal A\mid L_1,\ldots,L_5]
 =
 \frac{\sum_jL_j^2}{T^2}.
\]
Therefore,
\[
 J(z)=\E\left[\frac{\sum_jL_j^2}{T^2}\right].
\]

Since $L_j/c_j$ has the chi-squared distribution with
three degrees of freedom,
\[
 \E[e^{-xL_j}]=(1+2xc_j)^{-3/2},
 \qquad x\ge0.
\]
Differentiating twice with respect to $x$ gives
\[
 \E[L_j^2e^{-xL_j}]
 =
 15c_j^2(1+2xc_j)^{-7/2}.
\]
Using
\[
 \frac1{T^2}=\int_0^\infty x e^{-xT}\,dx,
\]
Tonelli's theorem and independence imply
\[
 \begin{aligned}
 J(z)
 =
 \int_0^\infty x
 \sum_{j=1}^5
 \E[L_j^2e^{-xL_j}]
 \prod_{k\ne j}\E[e^{-xL_k}]\,dx.
 \end{aligned}
\]
Substituting the preceding Gaussian expectations yields
\begin{equation}\label{eq:direct-conditional}
 \begin{aligned}
 J(z)=15\int_0^\infty &x
 \prod_{j=1}^5(1+2xc_j)^{-3/2}\\
 &\times\sum_{j=1}^5
 \left(\dfrac{c_j}{1+2xc_j}\right)^2\,dx.
 \end{aligned}
\end{equation}
We note that if all covariance eigenvalues
equal $c>0$, then
\[
 \begin{aligned}
 J
 &=
 75c^2\int_0^\infty x(1+2cx)^{-19/2}\,dx\\
 &=
 \frac{75}{4}\int_0^\infty t(1+t)^{-19/2}\,dt
 =
 \frac5{17}.
 \end{aligned}
\]
This agrees with the Brownian equilibrium value.

For the remaining integral \eqref{eq:direct-mean}, the weights
$z$ are divided into sectors according to their ordering.
Changes of variables integrate their singular powers explicitly,
leaving bounded importance weights. This follows the sector
integration approach of Ref.~\cite{Borinsky2023}.
At each of $\kappa=5.6,6$, we use $16$ independently scrambled
Sobol rules with
$2^{18}$ points each, or $4\,194\,304$ points in total.
We sum the numerator estimates over the 16 integration rules and divide by the sum of their denominator estimates.
Estimated $95\%$ intervals use variation across the independent
rules and the Student coefficient with $15$ degrees of freedom.

Writing $J_m$ for the approximation of
Eq.~\eqref{eq:direct-conditional} with quadrature order $m$,
we double $m$ from $48$ until, at each integration point,
\begin{equation}\label{eq:direct-quadrature-check}
 |J_{2m}(z)-J_m(z)|\le10^{-7}.
\end{equation}
This is a numerical convergence check. Independent checks include
an exact three-particle normalization integral and the
zero-coupling value $\E_{\pi_0}\mathcal A=5/17$. The numerical
control at $\kappa=0$ uses direct uniform-sphere integration
with $8$ independent rules of $2^{16}$ points and the Student
coefficient with $7$ degrees of freedom.

For the potential and density \eqref{eq:relative-potential}, the normalization is with respect to sphere surface measure. The pair drift uses $\nabla_z\phi_\eta(|z|)=K_\eta(z)$
\eqref{eq:kernel}, projected tangentially as in
Eq.~\eqref{eq:polar-generator}. Here $Z_{\kappa,\eta}$ normalizes
the density with respect to sphere surface measure. Using the same
quadrature points for the modified and singular weights gives
changes in the equilibrium mean $\E_{\pi_{\kappa,\eta}}\mathcal A-\E_{\pi_\kappa}\mathcal A$ of
$-0.0000524\pm0.0000140$ at $\kappa=5.6$ and
$-0.0002245\pm0.0000222$ at $\kappa=6$ for $\eta=0.005$
(estimated $95\%$ half-widths).

\bibliography{pre_07c5}
\end{document}